\documentclass[a4paper,onecolumn,11pt,unpublished]{quantumarticle}
\pdfoutput=1
\usepackage[utf8]{inputenc}
\usepackage[english]{babel}
\usepackage[T1]{fontenc}
\usepackage{amsmath,amssymb,amsfonts}
\usepackage{amsthm}
\usepackage{mathrsfs}
\usepackage{graphicx}
\usepackage{booktabs}
\usepackage{hyperref}
\usepackage[numbers]{natbib}

\newtheorem{theorem}{Theorem}
\newtheorem{lemma}[theorem]{Lemma}
\newtheorem{proposition}[theorem]{Proposition}

\DeclareMathOperator{\Tr}{Tr}

\begin{document}

\title{Typical behavior of the communication advantage of the quantum switch for Haar-random channels}

\author{Vaishnav Vattathode Prem}
\email{vaishnav.vattathodeprem@aalto.fi}
\affiliation{Department of Information and Communication Engineering, Aalto University, 02150 Espoo, Finland}
\author{Roberto Di Candia}
\affiliation{Department of Information and Communication Engineering, Aalto University, 02150 Espoo, Finland}
\affiliation{Dipartimento di Fisica, Universit\`a degli Studi di Pavia, Via Agostino Bassi 6, I-27100 Pavia, Italy}
\author{Alessandro Bisio}
\affiliation{Dipartimento di Fisica, Universit\`a degli Studi di Pavia, Via Agostino Bassi 6, I-27100 Pavia, Italy}
\author{Riku J\"antti}
\affiliation{Department of Information and Communication Engineering, Aalto University, 02150 Espoo, Finland}

\maketitle

\begin{abstract}
The quantum switch, which coherently controls the order in which quantum channels are applied, has been shown to enhance classical information transmission in certain structured channel models. Here, we investigate whether this advantage persists for typical quantum channels. We consider the quantum switch of two independent Haar-Stinespring random channels with system dimension $d$ and environment dimension $k$, comparing its communication capabilities with those of the corresponding channels applied in a fixed order.  We establish upper bounds, in terms of $d$ and $k$, on the differences between the Holevo and classical capacities of the switched and definite-order channels. Our approach compares both channels with the completely depolarizing channel by computing the relevant Choi-operator moments exactly using Weingarten calculus and combining them with concentration-of-measure techniques to obtain high-probability bounds on channel distances. Together with continuity bounds and purity arguments, these estimates yield the corresponding capacity bounds. In the asymptotic regime of large environment dimension, for fixed $d$, the random channels converge in probability to the completely depolarizing channel, while the capacity difference between the switched and definite-order channels converges in probability to the strictly positive value associated with the quantum switch of two completely depolarizing channels. When the system dimension also grows, both Holevo capacities vanish in probability whenever $k\gg d$, while the same holds for the classical capacities under the stronger condition $k\gg d(\log d)^2$. Consequently, the communication advantages vanish asymptotically. Finally, in the intermediate regime $d\ll k\ll d^2$, each random channel remains far from the completely depolarizing channel, although their composition approaches its Haar-averaged behavior.
\end{abstract}

\section{Introduction} \label{sec:introduction}
Indefinite causal order (ICO), which refers to situations where the order of physical operations is not fixed by any definite causal sequence, has recently attracted considerable research interest in quantum information theory (see Refs.~\cite{costa2026indefinitequantumcausality, Brukner2014causality} for overviews of the subject). A natural language for describing this phenomenon is provided by higher-order quantum maps, namely transformations whose inputs and outputs are themselves quantum operations~\cite{Chiribella2008supermaps, PhysRevA.80.022339,10.1098/rspa.2018.0706,taranto2025higherorderquantumoperations}. Correlations that cannot be explained by any definite causal order were first shown in Ref.~\cite{Oreshkov2012}, and causal nonseparability has since been characterized through causal witnesses and causal inequalities~\cite{Araujo2015witnessing, Branciard2016simplest}.

Among processes exhibiting ICO, the quantum switch~\cite{PhysRevA.88.022318} has received particular attention, as it allows coherent control over the order in which two quantum channels are applied. In particular, it has been shown that two channels with vanishing capacity can give rise to a channel with non-zero capacity when their order is coherently controlled~\cite{PhysRevLett.120.120502,Salek2018QuantumCI,Chiribella_2021,Abbott2020communication,PhysRevLett.129.230604}. Further studies have explored how coherently controlled channel order can mitigate noise and improve information transmission, including with more than two channels~\cite{Salek2018QuantumCI,e21101012,PhysRevA.101.012346,Chiribella2021cyclic,PhysRevLett.124.030502,PhysRevResearch.2.033292,10.1098/rspa.2022.0231}. The quantum switch has also been shown to offer advantages in channel discrimination~\cite{PhysRevA.86.040301}, computation~\cite{COLNAGHI20122940,Araujo2014computational,PhysRevLett.128.230503}, metrology~\cite{PhysRevLett.124.190503,PhysRevA.103.032615}, and thermodynamics~\cite{PhysRevLett.125.070603,PhysRevA.105.032217,Simonov_2023,PhysRevLett.131.240401}, and it has been realized experimentally, mostly in photonic platforms~\cite{Procopio2015,doi:10.1126/sciadv.1602589,PhysRevLett.121.090503,Rubino2021trajectories,Stromberg2023sagnac}, and considered for quantum key distribution~\cite{spencerwood2025indefinite,nandi2025breaking}.

The communication advantages of the quantum switch have been established for specific noise models, most notably depolarizing~\cite{PhysRevLett.120.120502} and Pauli channels~\cite{PhysRevA.111.012605}. These channels are highly symmetric and are described by a few parameters. This raises a basic question: is the advantage a typical feature of noisy channels, or does it rely on the special structure of these models? Random channels provide a natural framework for addressing this question, since they describe the behavior of generic noise rather than a particular model~\cite{10.1063/1.4936880}. Numerical studies of random qubit channels have shown that the quantum switch can either increase or decrease the Holevo capacity~\cite{PhysRevA.101.012340}. However, analytical results on the typical behavior of the switch, and in particular its dependence on the dimensions involved, are still lacking.

In this work, we address this question for two independent channels drawn from the Haar-Stinespring ensemble~\cite{hayden2008counterexamples, Collins2010,10.1063/5.0038838}. A channel $\mathcal{N}: \mathcal{L}(\mathbb{C}^d) \to \mathcal{L}(\mathbb{C}^d)$ from this ensemble is obtained by letting the system interact with an environment $\mathbb{C}^k$, prepared in a fixed state, through a Haar-random unitary $U \in \mathrm{U}(dk)$, and then tracing out the environment. The environment dimension $k$ controls how much information leaks out of the system. For $k=1$, the channel is unitary and noiseless, whereas as $k$ grows, a typical channel becomes increasingly noisy. For every $k$, its average over the ensemble is the completely depolarizing channel. We investigate how the communication advantage depends on the scaling of the environment dimension relative to the system dimension.

For two such channels with equal environment dimension $k$, we compare the Holevo and classical capacities of the switched and definite-order channels in the large-$k$ regime, first at fixed system dimension $d$ and then as $d$ grows as well.
The behavior obtained in both regimes can be understood by comparing the random channels with their Haar average. The Haar average of a Haar-Stinespring random channel is the completely depolarizing channel, for which the advantage of the quantum switch is strictly positive and decreases with system dimension $d$ \cite{PhysRevLett.120.120502}. For fixed $d$ and $k\to \infty$, our results show that the advantage converges to that of the completely depolarizing case, as expected. 

When $d$ also grows, we show that $k \gg d$ 
is sufficient for both the diamond norm distance between the two channels and the Holevo capacity difference to vanish with probability tending to one. For the regularized classical capacity, our bound requires the slightly stronger condition $k \gg d \log^2 d$.
In both cases, the capacity difference vanishes because the capacities of the switched and definite-order channels vanish themselves.
 Interestingly,
in the regime $d \ll k \ll d^2$, each individual random channel remains far from the completely depolarizing channel, whereas their definite-order and switched compositions become close to their depolarizing counterparts. Therefore, the combined channels, rather than the individual ones, behave like their Haar average.

The paper is organized as follows. Section~\ref{sec:main_results} states our main result and outlines its proof. Section~\ref{sec:preliminaries} introduces the necessary preliminaries and formulates the problem. Section~\ref{sec:bounding_the_communication_advantage} develops the analytical bounds on the communication advantage of the quantum switch. Section~\ref{sec:conclusion} summarizes our findings and discusses future directions. The proof of the diamond norm concentration inequality is given in Appendix~\ref{sec:concentration_of_diamond_distance_proof}, while Appendix~\ref{sec:computing_haar_random_averages} presents the Haar-averaged Choi moment calculations for the diamond norm bounds.

\section{Main results} \label{sec:main_results}
Our main result is the following theorem. The switched channel $\mathcal{N}_{\mathrm{sw}}$, the definite-order channel $\mathcal{N}_{\mathrm{def}}$, the switch of two completely depolarizing channels $\mathcal{N}_{\mathrm{sw}}^{\mathrm{dep}}$, and the capacities $\chi$ and $C$ are defined in Section~\ref{sec:preliminaries}.

\begin{theorem}\label{thm:main}
Let $\mathcal{N}_1$ and $\mathcal{N}_2$ be independent Haar-Stinespring random channels with system dimension $d\geq2$ and environment dimension $k\geq2$.
\begin{enumerate}
\item[(i)] For every fixed $d$, there is a constant $c_1>0$, depending only on $d$, such that, with probability at least $1-2/k$,
\begin{align}
\left|\chi(\mathcal{N}_{\mathrm{sw}})-\chi(\mathcal{N}_{\mathrm{def}})-\chi(\mathcal{N}_{\mathrm{sw}}^{\mathrm{dep}})\right|&\leq c_1\,\frac{(\log k)^{3/2}}{\sqrt{k}},\\
\left|C(\mathcal{N}_{\mathrm{sw}})-C(\mathcal{N}_{\mathrm{def}})-C(\mathcal{N}_{\mathrm{sw}}^{\mathrm{dep}})\right|&\leq c_1\,\frac{(\log k)^{3/2}}{\sqrt{k}},
\end{align}
where $C(\mathcal{N}_{\mathrm{sw}}^{\mathrm{dep}})=\chi(\mathcal{N}_{\mathrm{sw}}^{\mathrm{dep}})$ is non-zero for every $d$~\cite{PhysRevLett.120.120502}.
\item[(ii)] There is a universal constant $c_2>0$ such that, with probability at least $1-2e^{-d}$,
\begin{equation}
\left|\chi(\mathcal{N}_{\mathrm{sw}})-\chi(\mathcal{N}_{\mathrm{def}})\right|\leq c_2\left(\frac{1}{d^3}+\frac{d}{k}+\frac{d^2}{k^2}\right),
\end{equation}
and each of the two capacities, $\chi(\mathcal{N}_{\mathrm{sw}})$ and $\chi(\mathcal{N}_{\mathrm{def}})$, is also bounded by the right-hand side. Hence, if $d\to\infty$ and $k\gg d$, both the difference and the Holevo capacities vanish with probability tending to one.
\item[(iii)] There is a universal constant $c_3>0$ such that, with probability at least $1-2e^{-d^2}$,
\begin{equation}
\left|C(\mathcal{N}_{\mathrm{sw}})-C(\mathcal{N}_{\mathrm{def}})\right|\leq c_3\left(\frac{\log d}{d^2}+\sqrt{\frac{d}{k}}\,\log d\right),
\label{eq:theorem1eqforcapacities}
\end{equation}
and each of the two capacities, $C(\mathcal N_{\rm sw})$ and $C(\mathcal N_{\rm def})$, is also bounded by the right-hand side. Hence, if $d\to\infty$ and $k\gg d\log^2 d $, both the difference and the classical capacities vanish with probability tending to one.
\end{enumerate}
\end{theorem}

Theorem~\ref{thm:main} describes the typical behavior of the quantum switch for random channels with large environments. Part~(i) shows that, at fixed system dimension, the communication advantage converges to that of two depolarizing channels~\cite{PhysRevLett.120.120502}. This is because,  as $k$ grows, the random channels approach their Haar average, i.e., the completely depolarizing channel. Indeed, the proof of part~(i) compares both channels with their completely depolarizing counterparts. The expected diamond norm distances are bounded via the Hilbert-Schmidt norm of the Choi operators (Lemma~\ref{lem:diamond_HS_bound}), whose Haar averages can be computed explicitly using Weingarten calculus (Proposition~\ref{prop:betterbounds} and Appendix~\ref{sec:computing_haar_random_averages}). Concentration of measure extends these bounds to individual realizations (Theorem~\ref{thm:diamond_concentration} and Appendix~\ref{sec:concentration_of_diamond_distance_proof}), and Shirokov's continuity bound turns them into capacity bounds (Theorem~\ref{thm:Shirokov_continuity} and Sections~\ref{subsubsec:fixed_d_holevo} and~\ref{subsec:classical_capacity}). For the classical capacity, the same argument gives the regularized capacity $C(\mathcal{N}_{\mathrm{sw}}^{\mathrm{dep}})$ as the limit, which is in general hard to compute. Here, however, $\mathcal{N}_{\mathrm{sw}}^{\mathrm{dep}}$ is entanglement breaking, so that its Holevo capacity is additive and $C(\mathcal{N}_{\mathrm{sw}}^{\mathrm{dep}})=\chi(\mathcal{N}_{\mathrm{sw}}^{\mathrm{dep}})$ (Section~\ref{subsec:quantum_switch}). The Holevo and the classical capacity advantages therefore converge to the same value.

Parts~(ii) and~(iii) show that this advantage does not survive in high dimensions. As $d$ grows, the relevant quantity is the ratio of the environment to the system dimensions. Once $k\gg d$,  both the switched and the definite-order channels can transmit almost no classical information, and the vanishing advantage is a consequence of the vanishing of the capacities themselves, and it does not identify a regime in which communication remains possible but indefinite causal order offers no benefit. The proof makes this picture quantitative. The bound in Lemma~\ref{lem:diamond_HS_bound} loses a factor of $\sqrt{2d}$, which we reduce to $\sqrt{2}$ by averaging over a fixed input state, exploiting the invariance of the ensemble under unitary conjugation (Lemma~\ref{lem:input_state_bound}). We then extend the bound to all input states using an $\varepsilon$-net (Theorem~\ref{thm:uniform_bound}). Part~(ii) follows from a bound on the purity of the channel outputs, which controls each Holevo capacity directly (Lemma~\ref{lem:purity}, Proposition~\ref{prop:output_purity}, and Section~\ref{subsubsec:improved_joint}). Part~(iii) follows from Shirokov's continuity bound combined with Theorem~\ref{thm:uniform_bound} (Section~\ref{subsec:classical_capacity}), which costs an extra factor $\log d$ because the purity argument does not extend to the regularized capacity. 

Whether the switch provides an advantage when $k$ is comparable to or smaller than $d$, where the capacities can remain non-zero, is not settled by our results. A rank argument shows that, for $k\ll d$, the definite-order channel stays far from the completely depolarizing channel (Eq.~\eqref{eq:rank_bound_def}), so that the comparison on which our approach rests breaks down in this regime.

\section{Preliminaries} \label{sec:preliminaries}
We introduce the terminology and notation used throughout this paper. All Hilbert spaces considered are finite-dimensional. We denote $\mathbb{C}^d$ as a complex Hilbert space of dimension $d$ and $\mathcal{L}(\mathbb{C}^d)$ as the space of linear operators acting on it. A quantum state $\rho \in \mathcal{L}(\mathbb{C}^d)$ is represented by a density operator satisfying $\rho \ge 0$ and $\mathrm{Tr}(\rho)=1$. We consider linear maps $\mathcal{N}:\mathcal{L}(\mathbb{C}^{d_{\mathrm{in}}}) \to\mathcal{L}(\mathbb{C}^{d_{\mathrm{out}}})$, where $d_{\mathrm{in}}$ and $d_{\mathrm{out}}$ denote the input and output dimensions, respectively. For channels acting on the same $d$-dimensional system, we set $d_{\mathrm{in}}=d_{\mathrm{out}}=d$. We denote environment Hilbert spaces by $\mathbb{C}^k$, the identity operator by $I_d$, and the identity channel by $\mathrm{id}_d$. For asymptotic statements, we write $f=O(g)$ if $|f|\leq Cg$ for some constant $C>0$ and all sufficiently large arguments, and $f\lesssim g$ for an upper bound that holds to leading order. We write $f\ll g$, or equivalently $g\gg f$, if $f/g\to0$, and $f\sim g$ if $f/g\to1$. When a bound of the form $f=O(g)$ is stated to hold for all $d,k\geq2$, the inequality $|f|\leq Cg$ holds for all such $d$ and $k$, with $C$ independent of both. 

\subsection{Haar-random quantum channels and their composition} \label{subsec:haar_random_channels}
A quantum channel is a completely positive and trace-preserving (CPTP) linear map $\mathcal{N}:\mathcal{L}(\mathbb{C}^d) \to\mathcal{L}(\mathbb{C}^d)$ that describes the evolution of quantum states under physical processes, including noise and interactions with an environment. Quantum channels admit equivalent representations in terms of Kraus operators, Choi operators, and Stinespring dilations~\cite{Watrous2018,10.1063/5.0038838}. We primarily use the Choi and Stinespring representations, which are convenient for constructing and analyzing random quantum channels.

The Choi-Jamio{\l}kowski isomorphism associates a linear map with an operator on a bipartite Hilbert space. Let $|\Omega\rangle=\sum_{i=1}^{d}|i\rangle\otimes|i\rangle$ denote the unnormalized maximally entangled vector in $\mathbb{C}^d\otimes\mathbb{C}^d$. The Choi operator of $\mathcal{N}$ is defined as $J(\mathcal{N})=(\mathcal{N}\otimes\mathrm{id}_d)\bigl(|\Omega\rangle\langle\Omega|\bigr).$ The map $\mathcal{N}$ is CPTP if and only if $J(\mathcal{N})\geq 0$ and $\operatorname{Tr}_{1}[J(\mathcal{N})]=I_d$, where $\operatorname{Tr}_{1}$ denotes the partial trace over the first (output) subsystem. By the Stinespring representation, a quantum channel can be expressed in terms of an isometry $V:\mathbb{C}^d\to \mathbb{C}^d\otimes\mathbb{C}^k$ satisfying $V^\dagger V=I_d$, such that $\mathcal{N}(\rho)=\operatorname{Tr}_{E}\bigl[V\rho V^\dagger\bigr],$ where $\operatorname{Tr}_{E}$ denotes the partial trace over the environment $\mathbb{C}^k$. The isometry can be constructed as $V|\psi\rangle=U\bigl(|\psi\rangle\otimes|e\rangle\bigr),$ where $U\in\mathrm{U}(dk)$ is a unitary operator, $|e\rangle\in\mathbb{C}^k$ is a fixed normalized environment state, and $|\psi\rangle\in\mathbb{C}^d$. The Haar measure $\mu_H$ on the unitary group $\mathrm{U}(n)$ is the unique probability measure invariant under left and right multiplication~\cite{Mele2024introductiontohaar}. For a Haar-random unitary $U\in\mathrm{U}(n)$, the expectation of a function $f(U)$ is given by
\begin{equation}
\mathbb{E}_{U\sim\mu_H}[f(U)]=\int_{\mathrm{U}(n)}f(U)\,\mathrm{d}\mu_H(U),\label{eq:haar_expectation}
\end{equation}
where the expectation is evaluated entrywise for matrix-valued functions. Restricting a Haar-random unitary $U\in\mathrm{U}(dk)$ to the $d$-dimensional input subspace $\{|\psi\rangle\otimes|e\rangle : |\psi\rangle\in\mathbb{C}^d\}$, that is, setting $V=U\,(I_d\otimes|e\rangle)$, yields a Haar-random Stinespring isometry $V$, which defines a Haar-random quantum channel. By the invariance of the Haar measure, the resulting distribution does not depend on the choice of $|e\rangle$. We refer to this distribution as the Haar-Stinespring ensemble~\cite{10.1063/5.0038838}. Such isometries can also be generated from complex Ginibre matrices using a QR decomposition with appropriate phase corrections~\cite{9eafeb2573aa4d7a9d3f0f17ec8c9af5}. By the unitary invariance of the Haar measure, the ensemble average of a Haar-Stinespring channel $\mathcal{N}$ is the completely depolarizing channel, $\mathbb{E}_U[\mathcal{N}(\rho)] = \mathcal{N}_{\mathrm{dep}}(\rho):= \Tr(\rho) I_d/d$.

We consider two independent Haar-random quantum channels $\mathcal{N}_1$ and $\mathcal{N}_2$, with Stinespring isometries $V_i:\mathbb{C}^d\to\mathbb{C}^d\otimes\mathbb{C}^{k_i}$ for $i\in\{1,2\}$. Both channels have input and output dimension $d$, allowing composition in either order, while their environment dimensions $k_1$ and $k_2$ may differ. Since the composite channel does not depend on the choice of Stinespring dilation, we use the dilation obtained by applying the individual isometries sequentially~\cite{Lei_2024}. This construction depends explicitly on $V_1$ and $V_2$, which is required both for the Haar averages (see Appendix~\ref{sec:computing_haar_random_averages}) and for the Lipschitz estimates (see Appendix~\ref{sec:concentration_of_diamond_distance_proof}), and it places both channel orderings on the common environment $\mathbb{C}^{k_1}\otimes\mathbb{C}^{k_2}$, as needed for the quantum switch. It is given by
\begin{equation}
(\mathcal{N}_1\circ\mathcal{N}_2)(\rho)=\operatorname{Tr}_{E_1E_2}\Big[(V_1\otimes I_{E_2})V_2\rho V_2^\dagger(V_1^\dagger\otimes I_{E_2})\Big].\label{eq:composition_of_channels}
\end{equation}
Here, $I_{E_2}$ denotes the identity operator on $\mathbb{C}^{k_2}$, and the composite environment has dimension $k_1k_2$. Throughout this work, we take $\mathcal{N}_1\circ\mathcal{N}_2$ as the reference definite-order channel, denoted by $\mathcal{N}_{\mathrm{def}} :=\mathcal{N}_1\circ\mathcal{N}_2$ (see Fig.~\ref{fig:channel_orders}(b)). In the symmetric case $k_1=k_2$ considered in Section~\ref{sec:bounding_the_communication_advantage}, the two channels are identically distributed, so this choice of order entails no loss of generality. To compare $\mathcal{N}_{\mathrm{def}}$ with the switched channel on the same output space (see Section~\ref{subsec:holevo_capacity}), we also define its extension to the target-control output space as
\begin{equation}
\mathcal{N}_{\mathrm{def}}^{\mathrm{ext}}(\rho)=\mathcal{N}_{\mathrm{def}}(\rho)\otimes\frac{I_2}{2}.
\label{eq:Ndet_ext_mixed_control}
\end{equation}

\subsection{Quantum switch of Haar-random channels} \label{subsec:quantum_switch}
\begin{figure}[t]
\centering
\includegraphics[width=0.85\textwidth]{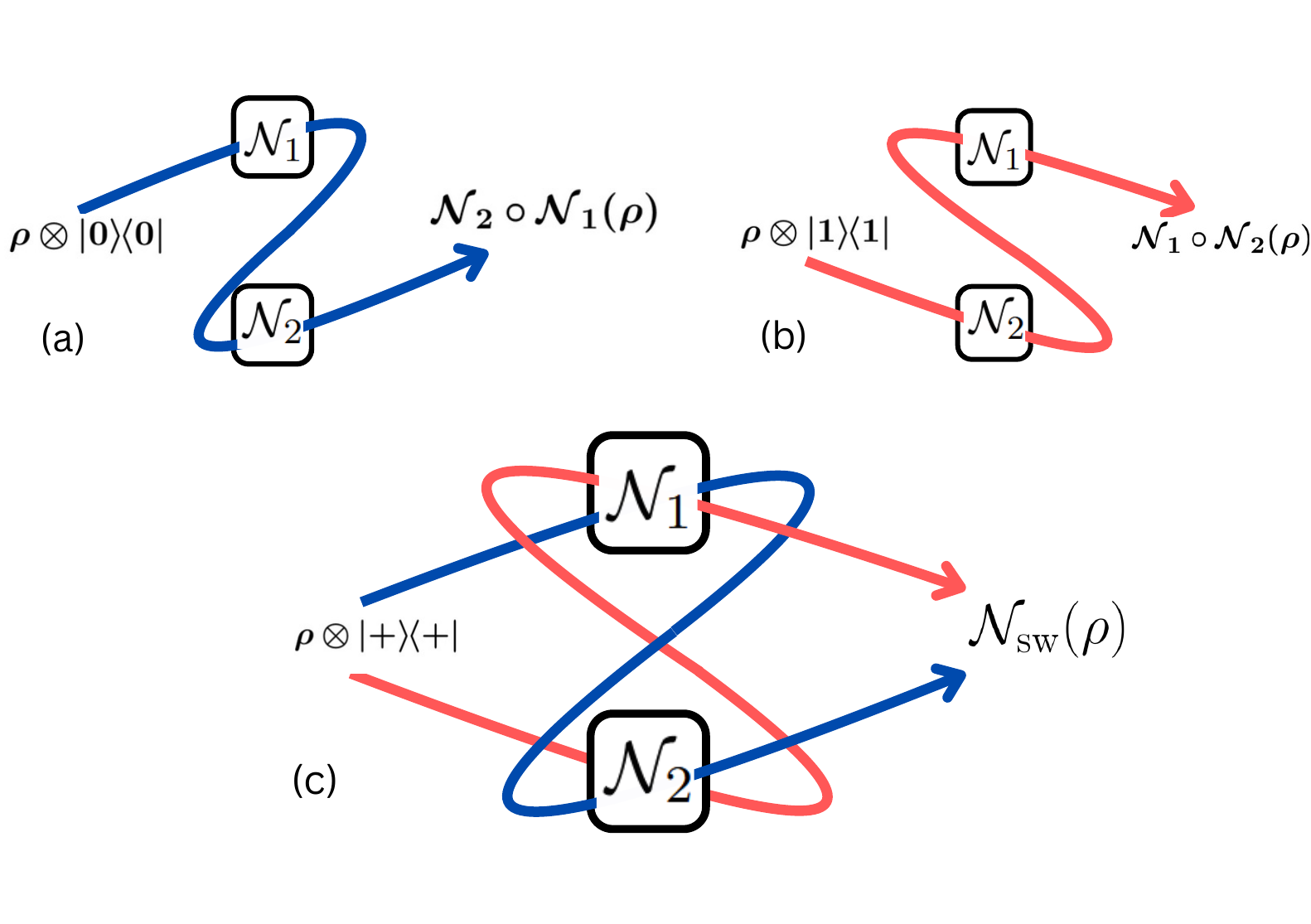}
\caption{Illustration of the two definite causal orders and the quantum switch. (a) and (b) The two channel orderings selected by the control states $|0\rangle\langle 0|$ and $|1\rangle\langle 1|$, respectively. Panel (b) corresponds to the reference definite-order channel $\mathcal{N}_{\mathrm{def}}=\mathcal{N}_1\circ\mathcal{N}_2$. (c) The quantum switch, in which the control state $|+\rangle\langle+|$ places the two channel orderings in a coherent superposition.} \label{fig:channel_orders}
\end{figure}

The quantum switch is a higher-order quantum process that coherently controls the order in which two quantum operations act on a target system through an auxiliary two-dimensional control system~\cite{PhysRevA.88.022318}, as illustrated in Fig.~\ref{fig:channel_orders}. For unitary operations $U_A$ and $U_B$, preparing the control in a superposition state produces a coherent superposition of the two orderings $U_BU_A$ and $U_AU_B$. This construction extends to general quantum channels $\mathcal{N}_1$ and $\mathcal{N}_2$ through their Kraus representations, and the resulting channel does not depend on the choice of Kraus decomposition~\cite{PhysRevA.88.022318, PhysRevLett.120.120502}. Moreover, this is the unique extension of the quantum switch to general channels that agrees with its action on unitary operations~\cite{Dong2023switch}.

Let $\{K_i^{(1)}\}_i$ and $\{K_j^{(2)}\}_j$ denote the Kraus operators of $\mathcal{N}_1$ and $\mathcal{N}_2$, respectively. The quantum switch $\mathcal{S}(\mathcal{N}_1,\mathcal{N}_2)$ acts on the joint target-control system and is described by the Kraus operators $ W_{ij}=K_j^{(2)}K_i^{(1)}\otimes|0\rangle\langle0|+K_i^{(1)}K_j^{(2)}\otimes|1\rangle\langle1|.$ For a target input state $\rho$ and a control state $\rho_c$, the action of the switched channel is
\begin{equation}
\mathcal{S}(\mathcal{N}_1,\mathcal{N}_2)(\rho\otimes\rho_c)=\sum_{i,j}W_{ij}(\rho\otimes\rho_c)W_{ij}^\dagger.\label{eq:quantum_switch_action}
\end{equation}
Throughout this work, we initialize the control in $\rho_c=|+\rangle\langle+|$, where $|+\rangle=(|0\rangle+|1\rangle)/\sqrt{2}$~\cite{PhysRevLett.120.120502}. We denote the resulting channel with fixed control input by $\mathcal{N}_{\mathrm{sw}}:\mathcal{L}(\mathbb{C}^d)\to\mathcal{L}(\mathbb{C}^d\otimes\mathbb{C}^2)$, with $\mathcal{N}_{\mathrm{sw}}(\rho) :=\mathcal{S}(\mathcal{N}_1,\mathcal{N}_2) (\rho\otimes|+\rangle\langle+|)$, whose action admits the block decomposition
\begin{equation}
\mathcal{N}_{\mathrm{sw}}(\rho)=\frac12\sum_{a,b=0}^{1}\Lambda_{ab}(\rho)\otimes|a\rangle\langle b|,\label{eq:switch_block_action}
\end{equation}
where $a,b\in\{0,1\}$ label the control basis states. Defining $A_{ij}=K_j^{(2)}K_i^{(1)}$ and $B_{ij}=K_i^{(1)}K_j^{(2)}$, the four maps are given by
\begin{equation}
\begin{aligned}
\Lambda_{00}(\rho)&=\sum_{i,j}A_{ij}\rho A_{ij}^\dagger,&\qquad\Lambda_{01}(\rho)&=\sum_{i,j}A_{ij}\rho B_{ij}^\dagger,\\
\Lambda_{10}(\rho)&=\sum_{i,j}B_{ij}\rho A_{ij}^\dagger,&\qquad\Lambda_{11}(\rho)&=\sum_{i,j}B_{ij}\rho B_{ij}^\dagger.
\end{aligned} \label{eq:Lambda_ab_expansion}
\end{equation}
Here, $\Lambda_{00}=\mathcal{N}_2\circ\mathcal{N}_1$ and $\Lambda_{11}=\mathcal{N}_1\circ\mathcal{N}_2$ describe the two definite-order compositions, while $\Lambda_{01}$ and $\Lambda_{10}$ encode the coherence between them. Tracing out the control yields an equal mixture of the two compositions, $\operatorname{Tr}_c[\mathcal{N}_{\mathrm{sw}}(\rho)] =\frac12\left[ (\mathcal{N}_2\circ\mathcal{N}_1)(\rho)+(\mathcal{N}_1\circ\mathcal{N}_2)(\rho)\right].$ For the subsequent analysis, we use the Choi representation of the switched channel. Let $J_{ab}:=J(\Lambda_{ab})$ denote the unnormalized Choi operators of the four maps. For this block representation, we order the Choi tensor factors as control, output target, and input reference, so that the Choi operator of the switched channel takes the form
\begin{equation}
J(\mathcal{N}_{\mathrm{sw}})=\frac12
\begin{pmatrix}
J_{00} & J_{01}\\
J_{10} & J_{11}
\end{pmatrix}. \label{eq:choi_switch_block}
\end{equation}

As a reference case, when both inputs are the completely depolarizing channel, one has $\Lambda_{00} = \Lambda_{11}= \mathcal{N}_{\mathrm{dep}}$ and $\Lambda_{01}(\rho)= \Lambda_{10}(\rho)=\rho/d^2$, so that $J_{00} = J_{11} = I_{d^2}/d$ and $J_{01} = J_{10} = |\Omega\rangle \langle \Omega |/d^2$. We denote the corresponding switched channel by $\mathcal{N}_{\mathrm{sw}}^{\mathrm{dep}}$. Its Holevo capacity is strictly positive and decreases with $d$, whereas $\mathcal{N}_{\mathrm{dep}} \circ \mathcal{N}_{\mathrm{dep}} = \mathcal{N}_{\mathrm{dep}}$ has zero capacity \cite{PhysRevLett.120.120502}.

Writing the control in the basis $|\pm\rangle$, Eq.~\eqref{eq:switch_block_action} for $\mathcal{N}_{\mathrm{sw}}^{\mathrm{dep}}$ becomes
\begin{equation}
\mathcal{N}_{\mathrm{sw}}^{\mathrm{dep}}(\rho)=q_+\,\mathcal{D}_{\lambda_+}(\rho)\otimes|+\rangle\langle+|+q_-\,\mathcal{D}_{\lambda_-}(\rho)\otimes|-\rangle\langle-|,\label{eq:switch_dep_decomposition}
\end{equation}
where $\mathcal{D}_\lambda(\rho):=\lambda\rho+(1-\lambda)I_d/d$ is a depolarizing channel, $q_\pm=(d^2\pm1)/(2d^2)$, $\lambda_+=1/(d^2+1)$, and $\lambda_-=-1/(d^2-1)$. Measuring the control in the basis $|\pm\rangle$ therefore tells the receiver which of two depolarizing channels acted on the target. This is the origin of the small but non-zero capacity of $\mathcal{N}_{\mathrm{sw}}^{\mathrm{dep}}$. The map $\mathcal{D}_\lambda$ is a quantum channel for $-1/(d^2-1)\leq\lambda\leq1$, and its Choi state is an isotropic state, which is separable if and only if $\lambda\leq1/(d+1)$~\cite{Horodecki1999reduction}. Both $\lambda_+$ and $\lambda_-$ satisfy this condition. Hence $\mathcal{D}_{\lambda_\pm}$, and therefore $\mathcal{N}_{\mathrm{sw}}^{\mathrm{dep}}$, are entanglement breaking~\cite{Horodecki2003EB}. As a consequence, the Holevo capacity of $\mathcal{N}_{\mathrm{sw}}^{\mathrm{dep}}$ is additive~\cite{Shor2002additivity}, and its classical capacity coincides with it, $C(\mathcal{N}_{\mathrm{sw}}^{\mathrm{dep}})=\chi(\mathcal{N}_{\mathrm{sw}}^{\mathrm{dep}})$.

\subsection{Holevo capacity and continuity bound} \label{subsec:holevo_capacity}
The Holevo capacity of a quantum channel $\mathcal{N}$ is defined as
\begin{equation}
\chi(\mathcal{N})=\max_{\{p_x,\rho_x\}}\left[ S\left(\sum_x p_x\mathcal{N}(\rho_x)\right)-\sum_x p_x S\left(\mathcal{N}(\rho_x)\right)\right],\label{eq:holevo_information}
\end{equation}
where the maximization is over ensembles of input states $\{p_x,\rho_x\}$, with probabilities $p_x$, and $S(\rho)=-\operatorname{Tr}(\rho\log_2\rho)$ denotes the von Neumann entropy. It gives the maximum rate of classical communication achievable with product-state encodings~\cite{Holevo1998capacity, Schumacher1997sending, Watrous2018}. The communication advantage of the quantum switch over the definite-order channel is given by the signed difference $\chi(\mathcal{N}_{\mathrm{sw}})-\chi(\mathcal{N}_{\mathrm{def}})$, where a positive value indicates that the quantum switch achieves a higher communication rate with product-state encodings. We bound its absolute value, $\left|\chi(\mathcal{N}_{\mathrm{sw}}) -\chi(\mathcal{N}_{\mathrm{def}}) \right|$, which limits both how much the quantum switch can increase and how much it can decrease the Holevo capacity. Since direct evaluation requires optimizing over input ensembles, we bound this difference using continuity estimates in the diamond norm. As the switched and definite-order channels have different output dimensions, we extend the latter by adjoining a maximally mixed control state, as defined in Eq.~\eqref{eq:Ndet_ext_mixed_control}. This provides a neutral extension that treats both control-basis states equally while preserving the Holevo capacity, $\chi(\mathcal{N}_{\mathrm{def}}^{\mathrm{ext}}) =\chi(\mathcal{N}_{\mathrm{def}})$, thereby allowing both channels to be compared on the same output space. The Holevo capacity is preserved because adjoining a fixed state leaves all entropy differences in Eq.~\eqref{eq:holevo_information} unchanged.

We apply the continuity bound for the Holevo capacity established by Shirokov~\cite{10.1063/1.4987135, PhysRevA.97.012332}\footnote{In Ref.~\cite{10.1063/1.4987135}, the bound is stated with $\varepsilon'=\frac12\|\Delta\|_{1\to1}$, where $\|\Delta\|_{1\to1}:=\sup_{X\neq0}\|\Delta(X)\|_1/\|X\|_1$ is the induced trace norm. Since $\|\Delta\|_{1\to1}\leq\|\Delta\|_\diamond$, we have $\varepsilon'\leq\varepsilon$. As both $\varepsilon\log_2(2d)$ and $g(\varepsilon)$ are non-decreasing in $\varepsilon\in[0,1]$, with $g'(\varepsilon)=\log_2\frac{1+\varepsilon}{\varepsilon}>0$, the bound in Eq.~\eqref{eq:holevo_continuity} follows.}, specialized here to the switched and extended definite-order channels.

\begin{theorem}[Holevo capacity continuity bound~{\cite[Proposition~29, Eq.~(75)]{10.1063/1.4987135}}] \label{thm:Shirokov_continuity}
Let $\mathcal{N}_{\mathrm{sw}}$ and $\mathcal{N}_{\mathrm{def}}^{\mathrm{ext}}$ be the switched and extended definite-order channels, respectively, with input dimension $d$ and output dimension $2d$. Defining
\begin{align}
\Delta:=\mathcal{N}_{\mathrm{sw}} -\mathcal{N}_{\mathrm{def}}^{\mathrm{ext}},\qquad \varepsilon:=\frac12\|\Delta\|_\diamond,
\end{align}
we have
\begin{equation}
\left| \chi(\mathcal{N}_{\mathrm{sw}}) -\chi(\mathcal{N}_{\mathrm{def}}) \right| \leq \varepsilon\log_2(2d)+g(\varepsilon), \label{eq:holevo_continuity}
\end{equation}
where $g(\varepsilon) =(1+\varepsilon)\log_2(1+\varepsilon) -\varepsilon\log_2\varepsilon$, with $g(0)=0$ and $\varepsilon\in[0,1]$.
\end{theorem}

The bound in Eq.~\eqref{eq:holevo_continuity} holds for any two channels with the same input and output spaces, with $\log_2(2d)$ replaced by the logarithm of the output dimension. In the following section, we also use it to compare $\mathcal{N}_{\mathrm{sw}}$ and $\mathcal{N}_{\mathrm{def}}$ with their completely depolarizing counterparts $\mathcal{N}_{\mathrm{sw}}^{\mathrm{dep}}$ and $\mathcal{N}_{\mathrm{dep}}$, respectively.

The continuity bound is expressed in terms of the diamond norm, which characterizes the optimal distinguishability of quantum channels when entangled inputs are allowed. For the Hermiticity-preserving map $\Delta:\mathcal{L}(\mathbb{C}^d) \to\mathcal{L}(\mathbb{C}^{2d})$, the diamond norm is defined as~\cite{Kitaev1997}
\begin{equation}
\|\Delta\|_\diamond:=\sup_{X\neq 0}\frac{\|(\Delta\otimes\mathrm{id}_d)(X)\|_1} {\|X\|_1}, \label{eq:diamond_norm_definition}
\end{equation}
where the supremum is over $X\in\mathcal{L}(\mathbb{C}^d\otimes\mathbb{C}^d)$. To bound the diamond norm, we also use the Schatten $p$-norms. For an operator $A$ and $1\leq p<\infty$, the Schatten $p$-norm is defined as $\|A\|_p:=\left(\operatorname{Tr}[(A^\dagger A)^{p/2}]\right)^{1/p}.$ The cases $p=1$, $p=2$, and $p=\infty$ correspond to the trace norm, Hilbert-Schmidt norm, and operator norm, respectively.

\section{Bounding the communication advantage of switched random channels} \label{sec:bounding_the_communication_advantage}
In this section, we derive upper bounds on the capacity differences between the switched and definite-order channels, and prove the results stated in Section~\ref{sec:main_results}. 
We first establish the concentration of the diamond norm distance around its Haar expectation, then bound this expectation using Haar-averaged Choi moments, and compare both channels with their completely depolarizing counterparts. In the joint limit, we then refine these bounds by averaging at a fixed input state and using an $\varepsilon$-net over input states, and we derive a direct bound on the purity of the channel outputs. Applying capacity continuity and purity bounds, we determine the limit of the Holevo capacity difference for fixed $d$, identify sufficient conditions for its asymptotic vanishing when $d$ grows, and extend the results to the regularized classical capacity.

\subsection{Concentration and Choi-based bound for the diamond norm distance} \label{subsec:diamond_concentration}
The continuity bound in Theorem~\ref{thm:Shirokov_continuity} relates the Holevo capacity difference to the diamond norm distance $\|\Delta\|_\diamond$ between the switched and extended definite-order channels. Since $\Delta$ depends on two independent Haar-random unitaries $U_i\in\mathrm{U}(dk_i)$, $i\in\{1,2\}$, the distance $\|\Delta\|_\diamond$ is a random variable with mean $\mathbb{E}\|\Delta\|_\diamond:=\mathbb{E}_{U_1, U_2}[\|\Delta\|_\diamond]$, where the expectation is taken over the product Haar measure, as in Eq.~\eqref{eq:haar_expectation}. Since $\|\Delta\|_\diamond$ is a Lipschitz function of $(U_1, U_2)$ with respect to the Hilbert-Schmidt metric, we can apply a concentration inequality for Lipschitz functions on products of compact matrix groups~\cite{Meckes_2019}, a tool widely used to establish typical properties in quantum information~\cite{Hayden2006generic}, which bounds its deviations from the mean. The resulting concentration bound is as follows.

\begin{theorem}[Concentration of the diamond norm distance] \label{thm:diamond_concentration}
Let $\mathcal{N}_1$ and $\mathcal{N}_2$ be independent Haar-random quantum channels generated by unitaries $U_i\in\mathrm{U}(dk_i)$, for $i\in\{1,2\}$. Then, the diamond norm distance $\|\Delta\|_\diamond$ concentrates around its expectation $\mathbb{E}\|\Delta\|_\diamond$. Specifically, for every $t>0$,
\begin{equation}
\mathbb{P}\left(\left|\|\Delta\|_\diamond-\mathbb{E}\|\Delta\|_\diamond\right|\leq t\right)\geq1-2\exp\left(-\frac{(\min\{dk_1,dk_2\}-2)t^2}{768}\right).\label{eq:diamond_concentration}
\end{equation}
\end{theorem}
The proof is provided in Appendix~\ref{sec:concentration_of_diamond_distance_proof}. Since the Lipschitz constant obtained there is independent of $d$, $k_1$, and $k_2$, Theorem~\ref{thm:diamond_concentration} shows that $\|\Delta\|_\diamond$ concentrates more sharply around its Haar expectation as $\min\{dk_1,dk_2\}$ grows. This motivates analyzing the mean diamond norm distance $\mathbb{E}\|\Delta\|_\diamond$ through Haar-averaged quantities.
The same argument applies to the distances $\|\mathcal{N}_{\mathrm{sw}} -\mathcal{N}_{\mathrm{sw}}^{\mathrm{dep}} \|_\diamond $ and $\|\mathcal{N}_{\mathrm{def}} -\mathcal{N}_{\mathrm{dep}}\|_\diamond $ of the two channels from their completely depolarizing counterparts. Since the reference channels are fixed, Eqs. \eqref{eq:switch_final_lipschitz_bound} and \eqref{eq:det_final_lipschitz_bound} show that these distances are Lipschitz with constant $2\sqrt{2}$, so that the concentration bound in Eq. \eqref{eq:diamond_concentration} holds for them with $768$ replaced by $192$.
 
We next bound the diamond norm of a Hermiticity-preserving map in terms of the Hilbert-Schmidt norm of its Choi operator.

\begin{lemma}[Diamond norm bound via the Choi operator]\label{lem:diamond_HS_bound}
Let $\Phi:\mathcal{L}(\mathbb{C}^{d_{\mathrm{in}}}) \to\mathcal{L}(\mathbb{C}^{d_{\mathrm{out}}})$ be a Hermiticity-preserving linear map. Then $\|\Phi\|_\diamond\leq \sqrt{d_{\mathrm{out}}}\,\|J(\Phi)\|_2,$ where $J(\Phi)$ is the unnormalized Choi operator of $\Phi$.
\end{lemma}
\begin{proof}
For a Hermiticity-preserving map, the diamond norm can be expressed in terms of the Choi operator as follows:
\begin{equation}
\|\Phi\|_\diamond=\sup_{\rho\in\mathcal{D}(\mathbb{C}^{d_{\mathrm{in}}})}\left\|\left(I_{d_{\mathrm{out}}}\otimes\sqrt{\rho}^{\,\mathsf{T}}\right) J(\Phi) \left(I_{d_{\mathrm{out}}}\otimes\sqrt{\rho}^{\,\mathsf{T}}\right) \right\|_1,\label{eq:diamond_filtered_choi}
\end{equation}
where $\mathcal{D}(\mathbb{C}^{d_{\mathrm{in}}})$ denotes the set of density operators on the input space, and the transpose is taken in the basis defining the Choi operator. For convenience, we set $R_\rho:=I_{d_{\mathrm{out}}}\otimes\sqrt{\rho}^{\,\mathsf{T}}$. For two operators $X$ and $Y$, the Schatten H\"older inequality states that $\|XY\|_1\leq\|X\|_p\|Y\|_q$, where $p,q\geq1$ satisfy $\frac{1}{p} + \frac{1}{q} = 1$. Applying it successively with $(p,q)=(\infty,1)$ and $(2,2)$ yields
\begin{equation}
\|R_\rho J(\Phi)R_\rho\|_1\leq \|R_\rho\|_\infty\|J(\Phi)R_\rho\|_1\leq \|R_\rho\|_\infty\|J(\Phi)\|_2\|R_\rho\|_2.\label{eq:filtered_choi_HS_bound}
\end{equation}
Since $\rho$ is a density operator, $\|R_\rho\|_\infty=\sqrt{\|\rho\|_\infty}\leq1$ and $ \|R_\rho\|_2^2 =d_{\mathrm{out}}\operatorname{Tr}\rho =d_{\mathrm{out}}.$ Consequently,
\begin{equation}
\|R_\rho J(\Phi)R_\rho\|_1\leq\sqrt{d_{\mathrm{out}}}\,\|J(\Phi)\|_2.
\end{equation}
Taking the supremum over $\rho$ completes the proof.
\end{proof}

For the channel difference $\Delta=\mathcal{N}_{\mathrm{sw}}-\mathcal{N}_{\mathrm{def}}^{\mathrm{ext}}$, with output dimension $d_{\mathrm{out}}=2d$, Lemma~\ref{lem:diamond_HS_bound} gives $\|\Delta\|_\diamond\leq \sqrt{2d}\,\|J(\Delta)\|_2.$ Since this bound holds for every realization of the Haar-random channels, taking expectations and applying the Cauchy–Schwarz inequality yields
\begin{equation}
\mathbb{E}\|\Delta\|_\diamond\leq \sqrt{2d}\,\left(\mathbb{E}\|J(\Delta)\|_2^2\right)^{1/2}.\label{eq:expected_diamond_HS_general}
\end{equation}

\subsection{Bounding the expected diamond norm distance} \label{subsec:expected_diamond_bound}
To bound the expected diamond norm distance $\mathbb{E}\|\Delta\|_\diamond$, we evaluate the squared Hilbert-Schmidt norm $\mathbb{E}\|J(\Delta)\|_2^2$ appearing in Eq.~\eqref{eq:expected_diamond_HS_general}. The switched-channel Choi operator is given by Eq.~\eqref{eq:choi_switch_block}. For the extended definite-order channel defined in Eq.~\eqref{eq:Ndet_ext_mixed_control}, the corresponding Choi operator is
\begin{equation}
J(\mathcal{N}_{\mathrm{def}}^{\mathrm{ext}})=\frac12
\begin{pmatrix}
J_{11} & 0\\
0 & J_{11}
\end{pmatrix}.\label{eq:choi_det_ext}
\end{equation}
Consequently, the Choi operator of the channel difference $\Delta$ takes the block form
\begin{equation}
J(\Delta) =\frac12
\begin{pmatrix}
J_{00}-J_{11} & J_{01}\\
J_{01}^{\dagger} & 0
\end{pmatrix},\label{eq:choi_difference_block}
\end{equation}
where we used $J_{10}=J_{01}^{\dagger}$. Since the squared Hilbert-Schmidt norm of a block matrix equals the sum of the squared Hilbert-Schmidt norms of its blocks, and $\|J_{01}^{\dagger}\|_2^2=\|J_{01}\|_2^2$, we obtain
\begin{equation}
\|J(\Delta)\|_2^2 =\frac14\|J_{00}-J_{11}\|_2^2 +\frac12\|J_{01}\|_2^2.\label{eq:HS_distance_reduced}
\end{equation}
Expanding the squared norms, using the Hermiticity of $J_{00}$ and $J_{11}$, and taking the Haar expectation, we obtain
\begin{equation}
\mathbb{E}\|J(\Delta)\|_2^2={}\frac14\mathbb{E}\operatorname{Tr}(J_{00}^2)+\frac14\mathbb{E}\operatorname{Tr}(J_{11}^2)-\frac12\mathbb{E}\operatorname{Tr}(J_{00}J_{11})+\frac12\mathbb{E}\operatorname{Tr}(J_{01}^{\dagger}J_{01}).\label{eq:expected_HS_distance_general}
\end{equation}
We evaluate the Haar expectations in Eq.~\eqref{eq:expected_HS_distance_general} using Weingarten calculus~\cite{Collins2006}, which expresses averages of products of Haar-distributed unitary matrix elements and their complex conjugates as permutation sums. We compute the individual Haar averages in Appendix~\ref{sec:computing_haar_random_averages}. Substituting these results into Eq.~\eqref{eq:expected_HS_distance_general}, we obtain
\begin{equation}
\begin{aligned}
\mathbb{E}\|J(\Delta)\|_2^2=&\frac{1}{4(d^2k_1^2-1)(d^2k_2^2-1)}\Bigl[4d^6k_1k_2+3d^4k_1^2k_2-d^4k_1^2+3d^4k_1k_2^2-8d^4k_1k_2\\
&\quad-3d^4k_1-d^4k_2^2-3d^4k_2+2d^2k_1^2k_2^2-3d^2k_1^2k_2-d^2k_1^2-3d^2k_1k_2^2\\
&\quad+2d^2k_1k_2+3d^2k_1-d^2k_2^2+3d^2k_2+4d^2+2k_1k_2-2\Bigr].
\end{aligned} \label{eq:expected_HS_distance_final_modified}
\end{equation}
For simplicity, we henceforth consider the symmetric case $k_1=k_2=k$, where both channels have the same environment dimension. Rather than applying Eq.~\eqref{eq:expected_diamond_HS_general} directly to $\Delta$, we obtain a sharper bound by comparing both channels with their completely depolarizing counterparts. Since $\mathcal{N}_1$ and $\mathcal{N}_2$ are independent with $\mathbb{E}[\mathcal{N}_i] = \mathcal{N}_{\mathrm{dep}}$, and the switched and composed channels depend linearly on each input channel, the Choi operators $J_{ab}$ in Eq.~\eqref{eq:choi_switch_block} average to their completely depolarizing values, $\mathbb{E}(J_{00}) = \mathbb{E}(J_{11}) = I_{d^2}/d$ and $\mathbb{E}(J_{01}) = |\Omega\rangle\langle\Omega|/d^2$. Hence 
\begin{align}
\mathbb{E}(J(\Delta)) = J(\Delta_{\mathrm{dep}}), \qquad  \Delta_{\mathrm{dep}} := \mathcal{N}_{\mathrm{sw}}^{\mathrm{dep}} - \mathcal{N}_{\mathrm{dep}} \otimes I_2/2, 
\end{align}
with   $\Delta_{\mathrm{dep}}(\rho) = \rho \otimes (|0\rangle\langle 1| + |1\rangle\langle 0|)/(2d^2)$. Then we have
\begin{align}
\|\Delta_{\mathrm{dep}}\|_\diamond = 1/d^2,\qquad \|J(\Delta_{\mathrm{dep}})\|_2^2 = 1/(2d^2). 
\end{align}
Since $\mathbb{E}(J(\Delta)) = J(\Delta_{\mathrm{dep}})$, it is also easy to check that  
\begin{align}
\mathbb{E}(\|J(\Delta)\|_2^2) = 1/(2d^2) + \mathbb{E}(\|J(\Delta) - J(\Delta_{\mathrm{dep}})\|_2^2).    
\end{align}
We will use these identities in the following Proposition.

\begin{proposition}[Comparison with the completely depolarizing case]\label{prop:betterbounds}
For $k_1 = k_2 = k$ we have:
\begin{align}
\frac{1}{d^2}\leq\mathbb{E}\left( \| \Delta\|_{\diamond}\right)&\leq \frac{1}{d^2}+\sqrt{2d}\left ( \mathbb{E}\left(\| J(\Delta)\|_2^2\right)-\frac{1}{2 d^2}\right )^{\frac12}\label{eq:sadwichdiamond1} \\
\mathbb{E}(\|\mathcal{N}_{\mathrm{sw}} - \mathcal{N}_{\mathrm{sw}}^{\mathrm{dep}}\|_\diamond)
&\leq\sqrt{2d}\left(\mathbb{E}\left(\|J(\mathcal{N}_{\mathrm{sw}}) - J(\mathcal{N}_{\mathrm{sw}}^{\mathrm{dep}})\|_2^2\right )\right)^{\frac12}\label{eq:upperbound-sw-swdep} \\
\mathbb{E}(\|\mathcal{N}_{\mathrm{def}} - \mathcal{N}_{\mathrm{dep}}\|_\diamond)
&\leq\sqrt{d}\left(\mathbb{E}\left(\|J(\mathcal{N}_{\mathrm{def}}) - J(\mathcal{N}_{\mathrm{dep}})\|_2^2\right )\right)^{\frac12}\label{eq:upperbound-def-dep}
\end{align}
where we have
\begin{align}
\mathbb{E}\left (\| J(\Delta)  \|_2^2 - \frac{1}{2d^2}\right) 
&= \frac{(d^2 - 1)(2d^6k^2 + 3d^4k^3 - 3d^4k^2 - 3d^4k - 3d^2 k^2 + 2d^2 + 1)} {2d^2(d^2k^2 - 1)^2},\label{eq:explicitaverageJdelta}\\ 
\mathbb{E}\left(\|J(\mathcal{N}_{\mathrm{sw}}) - J(\mathcal{N}_{\mathrm{sw}}^{\mathrm{dep}})\|_2^2 \right )
&=\frac{(d^2 - 1)(2d^6k^2 + 3d^4k^3 - 3d^4k^2 - 3d^4k - 2d^2 k^2 + 2d^2 + 1)} {2d^2(d^2k^2 - 1)^2}\
\label{eq:explicitaverageJswJswdep}\\
\mathbb{E}\left(\|J(\mathcal{N}_{\mathrm{def}}) - J(\mathcal{N}_{\mathrm{dep}})\|_2^2 \right )
& =\frac{(d^2 - 1)(d^4k^2 + d^2k^3  - 2d^2 k^2 - d^2k + 1)} {(d^2k^2  - 1)^2}\label{eq:explicitaverageJdefJdep}
\end{align}
\end{proposition}

\begin{proof}
From Jensen’s inequality, we have that
$\mathbb{E}(\|\Delta \|_{\diamond}) \geq \|\mathbb{E}(\Delta )\|_{\diamond}= \|\Delta_{\mathrm{dep}} \|_{\diamond} = \frac{1}{d^2}$ which is the lower bound of Eq. \eqref{eq:sadwichdiamond1}. The upper bound of Eq.~\eqref{eq:sadwichdiamond1} follows from the triangle inequality $\|\Delta\|_\diamond \leq \|\Delta_{\mathrm{dep}}\|_\diamond + \|\Delta-\Delta_{\mathrm{dep}}\|_\diamond$, the identity $\|\Delta_{\mathrm{dep}}\|_\diamond = \frac{1}{d^2}$, and Eq.~\eqref{eq:expected_diamond_HS_general} applied to the map $\Delta-\Delta_{\mathrm{dep}}$, together with the identity $\mathbb{E}(\|J(\Delta)\|_2^2) = 1/(2d^2) + \mathbb{E}(\|J(\Delta)-J(\Delta_{\mathrm{dep}})\|_2^2)$ derived above. The bounds~\eqref{eq:upperbound-sw-swdep} and~\eqref{eq:upperbound-def-dep} follow in the same way, recalling that the output dimensions are $2d$ and $d$, respectively. Since $\mathbb{E}(J_{00})=\mathbb{E}(J_{11})=I_{d^2}/d$ and $\mathbb{E}(J_{01})=|\Omega\rangle\langle\Omega|/d^2$, we have
\begin{align}
\mathbb{E}\left(\|J(\mathcal{N}_{\mathrm{sw}})-J(\mathcal{N}_{\mathrm{sw}}^{\mathrm{dep}})\|_2^2\right)
&= \frac14\, \mathbb{E}\left(\mathrm{Tr}[J_{00}^2]-1\right)+\frac14 \mathbb{E}\left(\mathrm{Tr}[J_{11}^2]-1\right) \nonumber\\
&+\frac12 \mathbb{E}\left(\mathrm{Tr}[J_{01}^\dagger J_{01}]-\frac{1}{d^2}\right),\\
\mathbb{E}\left(\|J(\mathcal{N}_{\mathrm{def}})-J(\mathcal{N}_{\mathrm{dep}})\|_2^2\right)
&= \mathbb{E}\left(\mathrm{Tr}[J_{11}^2]-1\right).
\end{align}
Then,  the identities of Eqs.~\eqref{eq:explicitaverageJdelta}, \eqref{eq:explicitaverageJswJswdep}, and \eqref{eq:explicitaverageJdefJdep} follow from Eqs.~\eqref{eq:expected_HS_distance_final_modified}, \eqref{eq:haar_average_J00_final},\eqref{eq:haar_average_J11_final}, and \eqref{eq:expected_J01_HS_moment}. From the explicit expressions in Eqs. \eqref{eq:explicitaverageJdelta}, \eqref{eq:explicitaverageJswJswdep}, and \eqref{eq:explicitaverageJdefJdep}, it is also immediate to see that all three quantities are upper bounded by \(C(d^2/k^2+1/k)\), for some universal constant \(C>0\) and for all \(d,k\geq 2\).
\end{proof}

To study the asymptotic communication
advantage, we analyze the bounds of Proposition \ref{prop:betterbounds} in two limits: fixed $d$ with $k\to\infty$, and joint scaling of $d,k\to\infty$.

\subsubsection{Fixed \texorpdfstring{$d$}{d} and \texorpdfstring{$k\to\infty$}{k to infinity}} \label{subsubsec:fixed_d_diamond}
For fixed $d$, expanding Eqs.~\eqref{eq:sadwichdiamond1} and~\eqref{eq:explicitaverageJdelta} in powers of $1/k$, we have
\begin{align}
\frac{1}{d^2} \leq \mathbb{E}\left( \| \Delta\|_{\diamond} \right)
&\leq\frac{1}{d^2}+ \sqrt{\frac{3(d^2-1)}{d}}\sqrt{\frac{1}{k}} + O(k^{-\frac{3}{2}}),
\label{eq:sadwichdiamond1largek} 
\end{align}
i.e., $\mathbb{E}\|\Delta\|_\diamond$ converges to $\|\Delta_{\mathrm{dep}}\|_\diamond = 1/d^2$, with corrections at most of order $k^{-1/2}$.Likewise, Eqs.~\eqref{eq:upperbound-sw-swdep}, \eqref{eq:upperbound-def-dep}, \eqref{eq:explicitaverageJswJswdep}, and~\eqref{eq:explicitaverageJdefJdep} give $\mathbb{E}\|\mathcal{N}_{\mathrm{sw}}-\mathcal{N}_{\mathrm{sw}}^{\mathrm{dep}}\|_\diamond=O(k^{-1/2})$ and $\mathbb{E}\|\mathcal{N}_{\mathrm{def}}-\mathcal{N}_{\mathrm{dep}}\|_\diamond=O(k^{-1/2})$, so that both channels approach their completely depolarizing counterparts. The same holds for each individual random channel. The Weingarten calculation of Appendix~\ref{sec:computing_haar_random_averages}, applied to a single channel, gives $\mathbb{E}\|J(\mathcal{N}_i)-J(\mathcal{N}_{\mathrm{dep}})\|_2^2=(d^2-1)(d^2k-1)/(d^2k^2-1)$, so that Lemma~\ref{lem:diamond_HS_bound} yields $\mathbb{E}\|\mathcal{N}_i-\mathcal{N}_{\mathrm{dep}}\|_\diamond=O(k^{-1/2})$ for $i\in\{1,2\}$.

\subsubsection{Joint scaling of \texorpdfstring{$d$}{d} and \texorpdfstring{$k$}{k}}
When $d,k\to\infty$, to leading order we have:
\begin{align}
\frac{1}{d^2}\leq \mathbb{E}\left(\|\Delta\|_\diamond\right)
&\lesssim \frac{1}{d^2} + \sqrt{\frac{3d}{k} + \frac{2d^3}{k^2}}
\label{eq:bestasimptboundultimatefrodelta}\\
\mathbb{E}\left(\|\mathcal{N}_{\mathrm{sw}}-\mathcal{N}_{\mathrm{sw}}^{\mathrm{dep}}\|_\diamond\right)
&\lesssim \sqrt{\frac{3d}{k} + \frac{2d^3}{k^2}}\label{eq:ultimateswvsswdepboundasimp}\\
\mathbb{E}\left(\|\mathcal{N}_{\mathrm{def}} - \mathcal{N}_{\mathrm{dep}}\|_\diamond\right)
&\lesssim \sqrt{\frac{d}{k} + \frac{d^3}{k^2}}. \label{eq:ultimatedefdepboundasimpt}
\end{align}
To analyze the asymptotic behavior, we consider three scaling regimes: $k\ll d^2$, $k\sim cd^2$ with fixed $c>0$, and $k\gg d^2$. The scale of $k$ of order $d^2$ provides a meaningful reference point, corresponding to the saturation of the Choi rank of a generic Haar-Stinespring random channel~\cite{10.1063/5.0038838}, and also distinguishes the dominant contributions to Eq.~\eqref{eq:bestasimptboundultimatefrodelta}. For $k\ll d^2$, the term $2d^3/k^2$ dominates, yielding $\mathbb{E}\|\Delta\|_\diamond =O(d^{3/2}/k)$. For $k\sim cd^2$, with fixed $c>0$, the $k$-dependent terms contribute at the same order, giving $\mathbb{E}\|\Delta\|_\diamond \lesssim \frac{1}{d^2}+\sqrt{(3/c+2/c^2)/d} =O(d^{-1/2})$. For $k\gg d^2$, the term $3d/k$ dominates, and $\mathbb{E}\|\Delta\|_\diamond =O(d^{-2}+\sqrt{\frac{d}{k}})$.

Hence, in the joint limit $d,k\to\infty$, the derived upper bound vanishes provided $d^3/k^2\to0$, or equivalently, $k\gg d^{3/2}$. From Eqs.~\eqref{eq:ultimateswvsswdepboundasimp} and  \eqref{eq:ultimatedefdepboundasimpt}, the same condition ensures that both $\mathbb{E}(\|\mathcal{N}_{\mathrm{sw}} - \mathcal{N}_{\mathrm{sw}}^{\mathrm{dep}} \|_\diamond)$ and $\mathbb{E}(\|\mathcal{N}_{\mathrm{def}} - \mathcal{N}_{\mathrm{dep}} \|_\diamond)$ also vanish.

The condition $k\gg d^{3/2}$ is a consequence of the factor $\sqrt{2d}$ in Lemma~\ref{lem:diamond_HS_bound}. For $k\ll d^2$, the dominant term $2d^3/k^2$ in Eq.~\eqref{eq:bestasimptboundultimatefrodelta} comes precisely from this factor, which is a worst-case estimate over all Choi operators. In the next subsection, we show that for the random maps considered here, it can be replaced by $\sqrt{2}$, improving the sufficient condition to $k\gg d$.

\subsection{Refined bound in the joint regime}\label{subsec:refined_joint}
The bounds of Proposition~\ref{prop:betterbounds} are limited by the factor $\sqrt{2d}$ in Lemma~\ref{lem:diamond_HS_bound}. This factor is the price of a worst-case argument. The lemma holds for every Hermiticity-preserving map and therefore cannot use any property of the random channels. In this subsection, we exploit one such property, namely the symmetry of the ensemble under unitary conjugation.

The idea is to exchange the order of the two steps used so far. Instead of bounding the diamond norm for each realization and then averaging, we first fix an input state and average over the ensemble. Only afterward do we make the bound hold for all input states at once. The first step is carried out in Lemma~\ref{lem:input_state_bound}, which removes a factor $\sqrt{d}$. The second step, in Theorem~\ref{thm:uniform_bound}, combines concentration of measure with a finite net of input states. The same strategy also yields a direct bound on the purity of the channel outputs, which we use in Section~\ref{subsubsec:improved_joint} to bound the Holevo capacities themselves.

Throughout this subsection, we work with the deviations of the Choi operators from their completely depolarizing values. Therefore, for the sake of a more compact notation, we define
\begin{equation}
G:=J(\Delta)-J(\Delta_{\mathrm{dep}}),\qquad G_{\mathrm{sw}}:=J(\mathcal{N}_{\mathrm{sw}})-J(\mathcal{N}_{\mathrm{sw}}^{\mathrm{dep}}),\qquad G_{\mathrm{def}}:=J(\mathcal{N}_{\mathrm{def}})-J(\mathcal{N}_{\mathrm{dep}}),
\end{equation}
whose second moments are given in Eqs.~\eqref{eq:explicitaverageJdelta}--\eqref{eq:explicitaverageJdefJdep}. All three operators are Hermitian, since the underlying maps are Hermiticity-preserving.

\subsubsection{Fixed input states}
We first bound the expected output trace norm for a fixed pure input state.
\begin{lemma}[Input-state bound]\label{lem:input_state_bound}
For $k_1=k_2=k$, $d\geq2$, and every pure state $|\psi\rangle\in\mathbb{C}^d\otimes\mathbb{C}^d$,
\begin{align}
\mathbb{E}\left\|\big((\Delta-\Delta_{\mathrm{dep}})\otimes\mathrm{id}_d\big)(|\psi\rangle\langle\psi|)\right\|_1&\leq\left(2\,\mathbb{E}\|G\|_2^2\right)^{1/2},\label{eq:input_bound_delta}\\
\mathbb{E}\left\|\big((\mathcal{N}_{\mathrm{sw}}-\mathcal{N}_{\mathrm{sw}}^{\mathrm{dep}})\otimes\mathrm{id}_d\big)(|\psi\rangle\langle\psi|)\right\|_1&\leq\left(2\,\mathbb{E}\|G_{\mathrm{sw}}\|_2^2\right)^{1/2},\label{eq:input_bound_sw}\\
\mathbb{E}\left\|\big((\mathcal{N}_{\mathrm{def}}-\mathcal{N}_{\mathrm{dep}})\otimes\mathrm{id}_d\big)(|\psi\rangle\langle\psi|)\right\|_1&\leq\left(\mathbb{E}\|G_{\mathrm{def}}\|_2^2\right)^{1/2}.\label{eq:input_bound_def}
\end{align}
\end{lemma}

\begin{proof}
We give the proof for Eq.~\eqref{eq:input_bound_delta}. The other two bounds follow in the same way, with output dimensions $2d$ and $d$, respectively. We first use the symmetry of the ensemble to determine the average of a quadratic form in $G$, and then apply the result to a fixed input state.

Conjugating both random channels by the same unitary does not change their joint distribution. Indeed, for any $U\in\mathrm{U}(d)$, acting on the system Hilbert space, replacing each isometry $V_i$ by $(U\otimes I_{E_i})V_iU^\dagger=(U\otimes I_{E_i})U_i(U^\dagger\otimes I_{E_i})(I_d\otimes|e\rangle_{E_i})$ leaves the joint distribution of $(V_1,V_2)$ unchanged, because $(U\otimes I_{E_i})U_i(U^\dagger\otimes I_{E_i})$ is again Haar distributed. Since the two Haar unitaries are independent, their transformed counterparts also remain independent. This replacement maps every Kraus operator $K$ to $UKU^\dagger$. As a result, $\mathcal{N}_{\mathrm{sw}}$ is mapped to $\mathrm{Ad}_{U\otimes I_2}\circ\mathcal{N}_{\mathrm{sw}}\circ\mathrm{Ad}_{U^\dagger}$ and $\mathcal{N}_{\mathrm{def}}$ to $\mathrm{Ad}_{U}\circ\mathcal{N}_{\mathrm{def}}\circ\mathrm{Ad}_{U^\dagger}$, where $\mathrm{Ad}_U(X):=UXU^\dagger$, while the completely depolarizing counterparts are left unchanged. On Choi operators, this transformation reads $J(\mathrm{Ad}_W\circ\Phi\circ\mathrm{Ad}_{U^\dagger})=(W\otimes {U}^*)J(\Phi)(W\otimes {U}^*)^\dagger$, where $U^*$ denotes complex conjugation. For arbitrary fixed operators $\sigma,\tau\in\mathcal{L}(\mathbb{C}^d)$, consider the bilinear form
\begin{equation}
B(\sigma,\tau):=\mathbb{E}\operatorname{Tr}\big[G\,(I_{2d}\otimes\sigma)\,G\,(I_{2d}\otimes\tau)\big].
\end{equation}
The invariance described above implies that $B(V\sigma V^\dagger,V\tau V^\dagger)=B(\sigma,\tau)$ for all $V\in\mathrm{U}(d)$. Writing $B(\sigma,\tau)=\operatorname{Tr}[(\sigma\otimes\tau)M]$ for an operator $M$ on $\mathbb{C}^d\otimes\mathbb{C}^d$, this means that $M$ commutes with $V\otimes V$ for all $V$. Therefore $M=\alpha I+\beta F$, where $F$ is the swap operator~\cite{Mele2024introductiontohaar}, and
\begin{equation}
B(\sigma,\tau)=\alpha\operatorname{Tr}(\sigma)\operatorname{Tr}(\tau)+\beta\operatorname{Tr}(\sigma\tau).\label{eq:invariant_form}
\end{equation}
For orthogonal unit vectors, say $|1\rangle$ and $|2\rangle$, Eq.~\eqref{eq:invariant_form} gives $\alpha=B(|1\rangle\langle1|,|2\rangle\langle2|)=\mathbb{E}\|(I_{2d}\otimes|2\rangle\langle2|)\,G\,(I_{2d}\otimes|1\rangle\langle1|)\|_2^2$, so that $\alpha\geq0$. For $\sigma=\tau=I_d/\sqrt{d}$, it gives $\alpha d+\beta=\mathbb{E}\|G\|_2^2/d$. These relations connect the invariant form to the previously computed second moment $\mathbb{E}\|G\|_2^2$.

Every pure state can be written as $|\psi\rangle=(I_d\otimes Y)|\Omega\rangle$ with $Y=Q\sqrt{\sigma}$, where $\sigma=Y^\dagger Y$ is a density operator and $Q$ is unitary. Then $((\Delta-\Delta_{\mathrm{dep}})\otimes\mathrm{id}_d)(|\psi\rangle\langle\psi|)=(I_{2d}\otimes Q)\,AGA\,(I_{2d}\otimes Q)^\dagger$, with $A:=I_{2d}\otimes\sqrt{\sigma}$. Writing $AGA=A^{1/2}(A^{1/2}GA^{1/2})A^{1/2}$, and by applying H\"older's inequality twice, we obtain 
\begin{equation}
\|AGA\|_1\leq\|A^{1/2}\|_4^2\,\|A^{1/2}GA^{1/2}\|_2=\sqrt{2d}\,\|A^{1/2}GA^{1/2}\|_2,
\end{equation}
where $\|A^{1/2}GA^{1/2}\|_2^2=\operatorname{Tr}[G(I_{2d}\otimes\sqrt{\sigma})G(I_{2d}\otimes\sqrt{\sigma})]$. Taking the expectation and using Jensen's inequality, Eq.~\eqref{eq:invariant_form}, $\alpha\geq0$, and $(\operatorname{Tr}\sqrt{\sigma})^2\leq d$, we obtain
\begin{equation}
\begin{aligned}
\mathbb{E}\|AGA\|_1&\leq\sqrt{2d}\,B\big(\sqrt{\sigma},\sqrt{\sigma}\big)^{1/2}=\sqrt{2d}\,\big(\alpha(\operatorname{Tr}\sqrt{\sigma})^2+\beta\big)^{1/2}\\
&\leq\sqrt{2d}\,(\alpha d+\beta)^{1/2}=\big(2\,\mathbb{E}\|G\|_2^2\big)^{1/2},
\end{aligned}
\end{equation}
which is Eq.~\eqref{eq:input_bound_delta}.
\end{proof}

For a fixed input state, the random fluctuations around the depolarizing reference are as small as their Hilbert-Schmidt norm suggests, up to a factor of $\sqrt{2}$ instead of $\sqrt{2d}$ in Lemma~\ref{lem:diamond_HS_bound}. The loss in Lemma~\ref{lem:diamond_HS_bound} comes from the worst case over all Choi operators, which the symmetric random ensemble does not realize. Lemma~\ref{lem:input_state_bound}, however, holds for a single input state, whereas the diamond norm is a supremum over all input states, which we control in the following theorem.

\subsubsection{Uniform bound over input states}
We now combine concentration of measure with a finite net of pure input states to extend the fixed input estimates to all inputs simultaneously, with high probability over the random channels.
\begin{theorem}[Uniform bound over input states]\label{thm:uniform_bound}
For $k_1=k_2=k$, $d\geq2$, every $\eta\in(0,1)$, and every $t>0$,
\begin{equation}
\mathbb{P}\left(\|\Delta-\Delta_{\mathrm{dep}}\|_\diamond\leq\frac{\left(2\,\mathbb{E}\|G\|_2^2\right)^{1/2}+t}{1-\eta}\right)\geq1-\left(\frac{5}{\eta}\right)^{2d^2}\exp\left(-\frac{(dk-2)t^2}{768}\right).\label{eq:uniform_bound}
\end{equation}
The same holds for $\|\mathcal{N}_{\mathrm{sw}}-\mathcal{N}_{\mathrm{sw}}^{\mathrm{dep}}\|_\diamond$ and $\|\mathcal{N}_{\mathrm{def}}-\mathcal{N}_{\mathrm{dep}}\|_\diamond$, with $\mathbb{E}\|G\|_2^2$ replaced by $\mathbb{E}\|G_{\mathrm{sw}}\|_2^2$ and $\mathbb{E}\|G_{\mathrm{def}}\|_2^2/2$, respectively, and with $768$ replaced by $192$.
\end{theorem}

\begin{proof}
For a pure state $|\psi\rangle\in\mathbb{C}^d\otimes\mathbb{C}^d$, let $F_\psi:=\|((\Delta-\Delta_{\mathrm{dep}})\otimes\mathrm{id}_d)(|\psi\rangle\langle\psi|)\|_1$ and clearly  $\|\Delta-\Delta_{\mathrm{dep}}\|_\diamond=\sup_\psi F_\psi$.
For fixed $\psi$, $F_\psi$ is a Lipschitz function of $(U_1,U_2)$ with constant $4\sqrt{2}$. Indeed, its variation between two realizations is bounded by $\|\Delta^{U_1,U_2}-\Delta^{U_1',U_2'}\|_\diamond$, to which Eqs.~\eqref{eq:switch_final_lipschitz_bound} and~\eqref{eq:det_final_lipschitz_bound} apply. Lemma~\ref{lem:concentration_of_lipschitz_functions} (Appendix~\ref{sec:concentration_of_diamond_distance_proof}) and Lemma~\ref{lem:input_state_bound} then give $\mathbb{P}\big(F_\psi\geq(2\,\mathbb{E}\|G\|_2^2)^{1/2}+t\big)\leq\exp(-(dk-2)t^2/768)$.

Since the input system and reference system each have dimension $d$, we construct a finite $\eta$-net over pure states of $\mathbb{C}^{d^2}$.
Let now $\mathcal{M}$ be a set of pure states with $|\mathcal{M}|\leq(5/\eta)^{2d^2}$ such that every pure state $\psi$ has an element $\psi'\in\mathcal{M}$ with $\||\psi\rangle\langle\psi|-|\psi'\rangle\langle\psi'|\|_1\leq\eta$~\cite[Lemma~II.4]{hayden2004randomizing} (see also Ref.~\cite{Hayden2006generic}). By the union bound, we have 
\begin{align}
\mathbb{P}\left(\max_{\psi' \in \mathcal{M}}F_{\psi'}\geq(2\,\mathbb{E}\|G\|_2^2)^{1/2}+t \right)\leq \left(\frac{5}{\eta}\right)^{2d^2} \exp(-(dk-2)t^2/768).   
 \end{align}

For every pure state $\psi$ and the corresponding $\psi'\in\mathcal{M}$, we have the bound $F_\psi\leq F_{\psi'}+\eta\|\Delta-\Delta_{\mathrm{dep}}\|_\diamond$. Taking the supremum over $\psi$ gives $\max_{\psi'\in\mathcal{M}}F_{\psi'} \geq (1-\eta)\|\Delta-\Delta_{\mathrm{dep}}\|_\diamond$, which finally implies Eq.~\eqref{eq:uniform_bound}. The other two cases follow similarly, with Lipschitz constant $2\sqrt{2}$.
\end{proof}

To turn Theorem~\ref{thm:uniform_bound} into an explicit estimate, we choose $\eta=1/2$ and $t^2=768(2\ln10+1)\,d^2/(dk-2)$, for which the failure probability in Eq.~\eqref{eq:uniform_bound} is at most $e^{-d^2}$. Since $\|\Delta_{\mathrm{dep}}\|_\diamond=1/d^2$ and, by Eq.~\eqref{eq:explicitaverageJdelta}, $2\,\mathbb{E}\|G\|_2^2\lesssim2d^2/k^2+3/k$, we obtain that, with probability at least $1-e^{-d^2}$,
\begin{equation}
\|\Delta\|_\diamond\leq\frac{1}{d^2}+2\left(2\,\mathbb{E}\|G\|_2^2\right)^{1/2}+2t=O\left(\frac{1}{d^2}+\frac{d}{k}+\sqrt{\frac{d}{k}}\right).\label{eq:refined_joint}
\end{equation}
By the same argument, $\|\mathcal{N}_{\mathrm{sw}}-\mathcal{N}_{\mathrm{sw}}^{\mathrm{dep}}\|_\diamond$ and $\|\mathcal{N}_{\mathrm{def}}-\mathcal{N}_{\mathrm{dep}}\|_\diamond$ are $O\big(d/k+\sqrt{d/k}\big)$ with probability at least $1-e^{-d^2}$. Hence, in the joint limit, $k\gg d$ is sufficient for these diamond norm distances to vanish with probability tending to one. Compared with Eq.~\eqref{eq:bestasimptboundultimatefrodelta}, the term of order $d^{3/2}/k$ is replaced by a term of order $d/k$. The price is a term of order $\sqrt{d/k}$ with a large numerical constant, $2t\approx131\sqrt{d/k}$, introduced by the net. This term is of the same order as the term $\sqrt{3d/k}$ in Eq.~\eqref{eq:bestasimptboundultimatefrodelta}. The refined bound therefore improves the scaling for $k\ll d^2$, whereas Eq.~\eqref{eq:bestasimptboundultimatefrodelta} remains preferable for $k\gg d^2$, owing to its smaller constants.

\subsubsection{Purity of the channel outputs}
As a second route to bounding the Holevo capacity, we use a more direct approach that avoids the logarithmic factor introduced by the continuity bound of Theorem~\ref{thm:Shirokov_continuity}. The idea is that a channel can transmit little classical information if all of its outputs are close to the maximally mixed state, and that closeness in Hilbert-Schmidt norm is already enough for this.

\begin{lemma}[Purity bound on the Holevo capacity]\label{lem:purity}
Let $\mathcal{N}$ be a quantum channel with output dimension $D$. Then
\begin{equation}
\chi(\mathcal{N})\leq\log_2\left(1+D\sup_{\rho}\left\|\mathcal{N}(\rho)-\frac{I_D}{D}\right\|_2^2\right),\label{eq:purity_bound}
\end{equation}
where the supremum is over input density operators.
\end{lemma}

\begin{proof}
For every input ensemble, the entropy of the average output is at most $\ log_2 D$. Then  the concavity of von Neumann entropy gives $\chi(\mathcal{N})\leq\log_2D-\min_\rho S(\mathcal{N}(\rho))$. The von Neumann entropy is bounded from below by the collision entropy, $S(\sigma)\geq-\log_2\operatorname{Tr}(\sigma^2)$, and $\operatorname{Tr}(\sigma^2)=1/D+\|\sigma-I_D/D\|_2^2$ for every density operator $\sigma$. Hence $\log_2D-S(\sigma)\leq\log_2(D\operatorname{Tr}\sigma^2)=\log_2(1+D\|\sigma-I_D/D\|_2^2)$, which gives Eq.~\eqref{eq:purity_bound}.
\end{proof}

To use Lemma~\ref{lem:purity}, we need to know how far the outputs of the random channels are from those of their depolarizing counterparts. The argument follows the same two steps as above, using the ensemble-symmetry argument of Lemma~\ref{lem:input_state_bound} and the concentration and finite-net method of Theorem~\ref{thm:uniform_bound}. Here, no reference system is involved, so the net is taken only over pure states of $\mathbb{C}^d$.

\begin{proposition}[Output fluctuations]\label{prop:output_purity}
For $k_1=k_2=k$ and $d\geq2$, let $t_d:=\big(192(2\ln10+1)\,d/(dk-2)\big)^{1/2}$. Then, with probability at least $1-e^{-d}$,
\begin{equation}
\sup_\rho\left\|(\mathcal{N}_{\mathrm{sw}}-\mathcal{N}_{\mathrm{sw}}^{\mathrm{dep}})(\rho)\right\|_2\leq2\left[\left(\frac{\mathbb{E}\|G_{\mathrm{sw}}\|_2^2}{d}\right)^{1/2}+t_d\right]=O\left(\frac{\sqrt{d}}{k}+\frac{1}{\sqrt{k}}\right),\label{eq:output_purity_sw}
\end{equation}
and the same holds for $\mathcal{N}_{\mathrm{def}}-\mathcal{N}_{\mathrm{dep}}$, with $\mathbb{E}\|G_{\mathrm{sw}}\|_2^2$ replaced by $\mathbb{E}\|G_{\mathrm{def}}\|_2^2$.
\end{proposition}

\begin{proof}
We write the proof for $\Phi:=\mathcal{N}_{\mathrm{sw}}-\mathcal{N}_{\mathrm{sw}}^{\mathrm{dep}}$. The definite-order case is identical.

For a pure state $\rho=|\psi\rangle\langle\psi|$, we have $\Phi(\rho)\otimes|\bar\psi\rangle\langle\bar\psi|=(I_{2d}\otimes|\bar\psi\rangle\langle\bar\psi|)\,G_{\mathrm{sw}}\,(I_{2d}\otimes|\bar\psi\rangle\langle\bar\psi|)$, where $|\bar\psi\rangle$ denotes the complex conjugate vector. Hence $\|\Phi(\rho)\|_2^2=\operatorname{Tr}[G_{\mathrm{sw}}(I_{2d}\otimes|\bar\psi\rangle\langle\bar\psi|)G_{\mathrm{sw}}(I_{2d}\otimes|\bar\psi\rangle\langle\bar\psi|)]$. The symmetry argument of Lemma~\ref{lem:input_state_bound}, applied to $G_{\mathrm{sw}}$, gives $\mathbb{E}\|\Phi(\rho)\|_2^2=\alpha+\beta\leq\alpha d+\beta=\mathbb{E}\|G_{\mathrm{sw}}\|_2^2/d$, where we used $\alpha\geq0$. By the Jensen inequality, $\mathbb{E}\|\Phi(\rho)\|_2\leq(\mathbb{E}\|G_{\mathrm{sw}}\|_2^2/d)^{1/2}$.

For fixed $\psi$, the function $h_\psi:=\|\Phi(|\psi\rangle\langle\psi|)\|_2$ is Lipschitz with constant $2\sqrt{2}$, since its variation between two realizations is at most $\|(\mathcal{N}_{\mathrm{sw}}^{U_1,U_2}-\mathcal{N}_{\mathrm{sw}}^{U_1',U_2'})(|\psi\rangle\langle\psi|)\|_1$, which is controlled by Eq.~\eqref{eq:switch_final_lipschitz_bound}. By Lemma~\ref{lem:concentration_of_lipschitz_functions} (Appendix~\ref{sec:concentration_of_diamond_distance_proof}), $h_\psi$ exceeds its mean by more than $t_d$ with probability at most $\exp(-(dk-2)t_d^2/192)$. We now take a net $\mathcal{M}$ of pure states of $\mathbb{C}^d$ with $\eta=1/2$, so that $|\mathcal{M}|\leq10^{2d}$~\cite[Lemma~II.4]{hayden2004randomizing}. By the union bound and the choice of $t_d$, with probability at least $1-e^{-d}$, $h_{\psi'}\leq(\mathbb{E}\|G_{\mathrm{sw}}\|_2^2/d)^{1/2}+t_d$ for all $\psi'\in\mathcal{M}$.

Let $B:=\sup_\psi h_\psi$, the supremum being over pure states. For every Hermitian operator $X$, decomposing $X$ into its eigenprojectors gives $\|\Phi(X)\|_2\leq B\|X\|_1$. Hence, for every pure state $\psi$ and the corresponding $\psi'\in\mathcal{M}$, $h_\psi\leq h_{\psi'}+B\,\||\psi\rangle\langle\psi|-|\psi'\rangle\langle\psi'|\|_1\leq h_{\psi'}+B/2$. Taking the supremum over $\psi$ gives $B\leq2\max_{\psi'\in\mathcal{M}}h_{\psi'}$. Finally, $\|\Phi(\rho)\|_2$ is convex in $\rho$, so its supremum over density operators is attained on pure states and equals $B$. The asymptotic form in Eq.~\eqref{eq:output_purity_sw} follows from Eqs.~\eqref{eq:explicitaverageJswJswdep} and~\eqref{eq:explicitaverageJdefJdep}, which give $\mathbb{E}\|G_{\mathrm{sw}}\|_2^2/d$ and $\mathbb{E}\|G_{\mathrm{def}}\|_2^2/d$ of order $d/k^2+1/(dk)$, and from $t_d=O(k^{-1/2})$.
\end{proof}

\subsubsection{Deterministic lower bounds}
While the preceding results establish sufficient conditions for convergence to the depolarizing reference channels, deterministic lower bounds identify regimes where such convergence is impossible. For the distance between the definite-order channel and its depolarizing counterpart, the condition $k\gg d$ cannot be relaxed to $k\ll d$, for any realization of the random channels. Indeed, the composition $\mathcal{N}_{\mathrm{def}}$ has a Stinespring dilation with environment dimension $k^2$. Its normalized Choi state $\omega_{\mathrm{def}}:=J(\mathcal{N}_{\mathrm{def}})/d$ therefore has rank at most $k^2$, whereas $J(\mathcal{N}_{\mathrm{dep}})/d=I_{d^2}/d^2$ has full rank. Measuring the projector onto the support of $\omega_{\mathrm{def}}$ distinguishes the two states, and gives
\begin{equation}
\|\mathcal{N}_{\mathrm{def}}-\mathcal{N}_{\mathrm{dep}}\|_\diamond\geq\left\|\omega_{\mathrm{def}}-\frac{I_{d^2}}{d^2}\right\|_1\geq2\max\left\{0,\,1-\frac{k^2}{d^2}\right\}.\label{eq:rank_bound_def}
\end{equation}
Hence, for $k\ll d$, the definite-order channel is almost perfectly distinguishable from the completely depolarizing channel. Together with Theorem~\ref{thm:uniform_bound}, this identifies $k$ of order $d$ as the crossover scale for this distance. The same argument, applied to a single channel whose Choi state has rank at most $k$, gives
\begin{equation}
\|\mathcal{N}_i-\mathcal{N}_{\mathrm{dep}}\|_\diamond\geq2\max\left\{0,\,1-\frac{k}{d^2}\right\},\qquad i\in\{1,2\}.\label{eq:rank_bound_single}
\end{equation}
Thus, for $d\ll k\ll d^2$, each individual random channel remains far from the completely depolarizing channel, while, by Theorem~\ref{thm:uniform_bound}, their composition and their switch are close to their respective depolarizing counterparts. In this regime, it is the compositions of the two channels, and not the individual channels, that behave as their Haar average. We stress that Eqs.~\eqref{eq:rank_bound_def} and~\eqref{eq:rank_bound_single} concern distances to the reference channels and do not provide a lower bound on the communication advantage.

\subsection{Holevo capacity difference of the quantum switch}\label{subsec:communication_advantage}
We now bound the difference in Holevo capacity between the switched and definite-order channels using Theorem~\ref{thm:Shirokov_continuity}. Since the preceding analysis bounds expected diamond norm distances, we use the concentration result in Theorem~\ref{thm:diamond_concentration}, together with its analogue for distances from the completely depolarizing counterparts given in Section~\ref{subsec:diamond_concentration}, to relate them to individual Haar-random channel realizations. In particular, for any $t>0$, $ \|\Delta\|_\diamond \leq \mathbb{E}\|\Delta\|_\diamond+t$ with the probability specified in Eq.~\eqref{eq:diamond_concentration}. Choosing $t\to0$ such that $dkt^2\to\infty$ ensures that the deviation vanishes with probability tending to one. For fixed $d$, this holds for any $t\to0$ with $kt^2\to\infty$. In the joint limit, we take $t$ of the same order as the corresponding bound on $\mathbb{E}\|\Delta\|_\diamond$, namely $t=d^{3/2}/k$ for $d^{3/2}\ll k\ll d^2$, $t=d^{-1/2}$ for $k\sim cd^2$, and $t=(d/k)^{1/2}$ for $k\gg d^2$. In all cases $t\to0$ and $dkt^2\to\infty$, so that, with probability tending to one, $\|\Delta\|_\diamond$ is bounded by a quantity of the same order as the bound on its expectation, and the same holds for the distances from the completely depolarizing counterparts. We therefore apply the expected diamond norm bounds to the Holevo continuity inequality, accounting for this vanishing deviation, in two asymptotic regimes: fixed $d$ with $k\to\infty$, and joint scaling of $d,k\to\infty$. In the joint limit, we first follow this route, and then, in Section~\ref{subsubsec:improved_joint}, we use the refined results of Section~\ref{subsec:refined_joint}, which hold directly with high probability, to obtain weaker sufficient conditions.

\subsubsection{\texorpdfstring{Fixed $d$ and $k\to\infty$}{Fixed d and k to infinity}}\label{subsubsec:fixed_d_holevo}
For fixed $d$, Section~\ref{subsubsec:fixed_d_diamond} shows that $\mathbb{E}\|\mathcal{N}_{\mathrm{sw}}-\mathcal{N}_{\mathrm{sw}}^{\mathrm{dep}}\|_\diamond$ and $\mathbb{E}\|\mathcal{N}_{\mathrm{def}}-\mathcal{N}_{\mathrm{dep}}\|_\diamond$ are $O(k^{-1/2})$. Since both distances are Lipschitz with constant $2\sqrt{2}$ (Section~\ref{subsec:diamond_concentration}), Eq.~\eqref{eq:unitary_concentration_general} with $t=\sqrt{192\ln k/(dk-2)}$ implies that each of them exceeds its expectation by more than $t$ with probability at most $1/k$. Hence, with probability at least $1-2/k$, both $\varepsilon_{\mathrm{sw}}:=\frac12\|\mathcal{N}_{\mathrm{sw}}-\mathcal{N}_{\mathrm{sw}}^{\mathrm{dep}}\|_\diamond$ and $\varepsilon_{\mathrm{def}}:=\frac12\|\mathcal{N}_{\mathrm{def}}-\mathcal{N}_{\mathrm{dep}}\|_\diamond$ are $O\bigl(\sqrt{\ln k/k}\bigr)$. Applying Theorem~\ref{thm:Shirokov_continuity} to the pairs $(\mathcal{N}_{\mathrm{sw}},\mathcal{N}_{\mathrm{sw}}^{\mathrm{dep}})$ and $(\mathcal{N}_{\mathrm{def}},\mathcal{N}_{\mathrm{dep}})$, whose output dimensions are $2d$ and $d$, respectively, and using $\chi(\mathcal{N}_{\mathrm{dep}})=0$, we obtain, with probability at least $1-2/k$,
\begin{equation}
\begin{aligned}
\left|\chi(\mathcal{N}_{\mathrm{sw}})-\chi(\mathcal{N}_{\mathrm{def}})-\chi(\mathcal{N}_{\mathrm{sw}}^{\mathrm{dep}})\right|
&\leq \varepsilon_{\mathrm{sw}}\log_2(2d)+g(\varepsilon_{\mathrm{sw}})+\varepsilon_{\mathrm{def}}\log_2 d+g(\varepsilon_{\mathrm{def}})\\
&=O\!\left(\frac{(\log k)^{3/2}}{\sqrt{k}}\right),
\end{aligned}\label{eq:holevo_advantage_fixed_d}
\end{equation}
where we used $g(\varepsilon)=O(\varepsilon\log(1/\varepsilon))$ as $\varepsilon\to0$. The limit $\chi(\mathcal{N}_{\mathrm{sw}}^{\mathrm{dep}})$ is strictly positive for every finite $d$, approximately $0.049$ bits for $d=2$~\cite{PhysRevLett.120.120502}. Hence, for fixed $d\geq2$ and sufficiently large $k$, the quantum switch provides, with probability at least $1-2/k$, a strictly positive Holevo capacity advantage. Its distance from the value of the completely depolarizing case is bounded by $O\bigl((\log k)^{3/2}/\sqrt{k}\bigr)$. Since $d$ is fixed, all the bounds used here hold for every $k\geq2$ with constants depending only on $d$, so that Eq.~\eqref{eq:holevo_advantage_fixed_d} proves Theorem~\ref{thm:main}(i) for the Holevo capacity. The classical capacity is treated in Section~\ref{subsec:classical_capacity}.

\subsubsection{Joint scaling of \texorpdfstring{$d$}{d} and \texorpdfstring{$k$}{k}}\label{subsubsec:joint_holevo}
In the joint limit $d,k\to\infty$, we bound the Holevo capacity difference using Eq.~\eqref{eq:bestasimptboundultimatefrodelta} and consider the same three scaling regimes. For $k\ll d^2$, the expected diamond norm upper bound scales as $O(d^{3/2}/k)$. This bound vanishes when $k\gg d^{3/2}$, whereas for $k\lesssim d^{3/2}$, it does not establish asymptotic vanishing. We therefore consider the regime $d^{3/2}\ll k\ll d^2$, where Theorem~\ref{thm:diamond_concentration} implies, with probability tending to one, $\varepsilon=\frac12\|\Delta\|_{\diamond} =O\left(\frac{d^{3/2}}{k}\right)\longrightarrow 0.$ Applying the continuity bound in Eq.~\eqref{eq:holevo_continuity}, we obtain $\varepsilon\log_2(2d)=O\left(\frac{d^{3/2}}{k}\log_2 d\right)$. Moreover, since $g$ is increasing and $g(\varepsilon) =O(\varepsilon\log_2(1/\varepsilon))$ as $\varepsilon\to0$, we have $g(\varepsilon)=O\left(\frac{d^{3/2}}{k}\log_2\frac{k}{d^{3/2}}\right).$ Combining these contributions yields
\begin{equation}
\begin{aligned}
\left|\chi(\mathcal{N}_{\mathrm{sw}})-\chi(\mathcal{N}_{\mathrm{def}})\right|&=O\left(\frac{d^{3/2}}{k}\log_2 d+\frac{d^{3/2}}{k}\log_2\frac{k}{d^{3/2}}\right)\\&=O\left(\frac{d^{3/2}}{k}\log_2\frac{k}{\sqrt{d}}\right).\label{eq:holevo_subcritical_asymptotic}
\end{aligned}
\end{equation}
Hence, the Holevo capacity difference vanishes, provided $\frac{d^{3/2}}{k}\log_2\left(\frac{k}{\sqrt{d}}\right)\longrightarrow 0.$ Since $k\ll d^2$ implies $\log_2(k/\sqrt{d})=O(\log d)$, the condition $k\gg d^{3/2}\log d$ is sufficient for asymptotic vanishing in this regime. For $k\sim cd^2$, with fixed $c>0$, the expected diamond norm upper bound is $O(d^{-1/2})$, and for $k\gg d^2$ it is $O(d^{-2}+(d/k)^{1/2})$, which is also $O(d^{-1/2})$. By Theorem~\ref{thm:diamond_concentration}, $\varepsilon =O(d^{-1/2})\longrightarrow0$ with probability tending to one in both cases. Consequently, $\varepsilon\log_2(2d)= O\left(\frac{\log_2 d}{\sqrt{d}}\right)$ and $g(\varepsilon)=O\left(\frac{\log_2 d}{\sqrt{d}}\right).$ The continuity bound therefore gives $\left|\chi(\mathcal{N}_{\mathrm{sw}})-\chi(\mathcal{N}_{\mathrm{def}})\right|=O\left(\frac{\log_2 d}{\sqrt{d}}\right)\longrightarrow0.$ Overall, $k\gg d^{3/2}\log d$ is sufficient for the Holevo capacity difference to vanish with probability tending to one in the joint asymptotic limit.

In this regime, the Holevo capacities of the switched and definite-order channels themselves vanish. By Eqs.~\eqref{eq:ultimateswvsswdepboundasimp} and~\eqref{eq:ultimatedefdepboundasimpt} and the concentration bound of Section~\ref{subsec:diamond_concentration}, $\varepsilon_{\mathrm{sw}}$ and $\varepsilon_{\mathrm{def}}$ satisfy, with probability tending to one, bounds at most of the same order as those on $\varepsilon$. Theorem~\ref{thm:Shirokov_continuity}, in its general form, then gives $\chi(\mathcal{N}_{\mathrm{def}})\leq\varepsilon_{\mathrm{def}}\log_2 d+g(\varepsilon_{\mathrm{def}})\to0$ and $\chi(\mathcal{N}_{\mathrm{sw}})\leq\chi(\mathcal{N}_{\mathrm{sw}}^{\mathrm{dep}})+\varepsilon_{\mathrm{sw}}\log_2(2d)+g(\varepsilon_{\mathrm{sw}})\to0$, where $\chi(\mathcal{N}_{\mathrm{sw}}^{\mathrm{dep}})\leq\frac{\log_2(2d)}{2d^2}+g\bigl(\frac{1}{2d^2}\bigr)\to0$ follows from Theorem~\ref{thm:Shirokov_continuity} applied to $\mathcal{N}_{\mathrm{sw}}^{\mathrm{dep}}$ and $\mathcal{N}_{\mathrm{dep}}\otimes I_2/2$, which has zero Holevo capacity and lies at distance $\frac12\|\Delta_{\mathrm{dep}}\|_\diamond=\frac{1}{2d^2}$. The vanishing capacity difference thus reflects that both channels approach their completely depolarizing counterparts.

\subsubsection{Improved conditions in the joint regime}\label{subsubsec:improved_joint}
The condition $k\gg d^{3/2}\log d$ inherits the factor $\sqrt{2d}$ of Lemma~\ref{lem:diamond_HS_bound}. We now weaken it using the results of Section~\ref{subsec:refined_joint} in two routes.

\emph{First route: continuity bound with the refined diamond norm estimate.} For $k\gg d$, Eq.~\eqref{eq:refined_joint} gives, with probability at least $1-e^{-d^2}$, $\varepsilon=\frac12\|\Delta\|_\diamond\leq\bar\varepsilon=O\big(d^{-2}+\sqrt{d/k}\big)$. Since $g$ is increasing, $g(\varepsilon)=O(\varepsilon\log_2(1/\varepsilon))$ as $\varepsilon\to0$, and $\log_2(1/\bar\varepsilon)=O(\log d)$, Eq.~\eqref{eq:holevo_continuity} yields
\begin{equation}
\left|\chi(\mathcal{N}_{\mathrm{sw}})-\chi(\mathcal{N}_{\mathrm{def}})\right|=O\left(\frac{\log d}{d^2}+\sqrt{\frac{d}{k}}\,\log d\right).\label{eq:holevo_refined_continuity}
\end{equation}
This vanishes provided $k\gg d\log^2 d$. The logarithm comes from the factor $\log_2(2d)$ in the continuity bound, which multiplies the distance between the channels.

\emph{Second route: purity of the outputs.} A more direct argument removes this logarithm. We bound $\chi(\mathcal{N}_{\mathrm{sw}})$ and $\chi(\mathcal{N}_{\mathrm{def}})$ separately from above with Lemma~\ref{lem:purity}. Since both capacities are non-negative, these upper bounds also control their difference, because $|a-b|\leq\max\{a,b\}$ for all $a,b\geq0$. For the definite-order channel, the output dimension is $D=d$ and $\mathcal{N}_{\mathrm{dep}}(\rho)=I_d/d$. Proposition~\ref{prop:output_purity} therefore gives $\sup_\rho\|\mathcal{N}_{\mathrm{def}}(\rho)-I_d/d\|_2^2=O(d/k^2+1/k)$, and hence
\begin{equation}
\chi(\mathcal{N}_{\mathrm{def}})\leq\log_2\left(1+O\left(\frac{d}{k}+\frac{d^2}{k^2}\right)\right)=O\left(\frac{d}{k}+\frac{d^2}{k^2}\right).\label{eq:holevo_def_purity}
\end{equation}
For the switched channel, the output dimension is $D = 2d$, and the reference $\mathcal{N}_{\mathrm{sw}}^{\mathrm{dep}}$ is not exactly maximally mixed. Indeed, $\mathcal{N}_{\mathrm{sw}}^{\mathrm{dep}}(\rho)-I_{2d}/(2d)=\Delta_{\mathrm{dep}}(\rho)=\rho\otimes(|0\rangle\langle1|+|1\rangle\langle0|)/(2d^2)$, whose squared Hilbert-Schmidt norm is $\operatorname{Tr}(\rho^2)/(2d^4)\leq1/(2d^4)$. Combining this with Proposition~\ref{prop:output_purity} and the inequality $\|A+B\|_2^2\leq2\|A\|_2^2+2\|B\|_2^2$, we obtain
\begin{equation}
\chi(\mathcal{N}_{\mathrm{sw}})\leq \log_2\left(1+2d\left[O\left(\frac{1}{k}+\frac{d}{k^2}\right)+\frac{1}{d^4}\right]\right)=O\left(\frac{1}{d^3}+\frac{d}{k}+\frac{d^2}{k^2}\right).\label{eq:holevo_sw_purity}
\end{equation}
Both bounds hold simultaneously with probability at least $1-2e^{-d}$. Consequently,
\begin{equation}
\left|\chi(\mathcal{N}_{\mathrm{sw}})-\chi(\mathcal{N}_{\mathrm{def}})\right|\leq\max\left\{\chi(\mathcal{N}_{\mathrm{sw}}),\chi(\mathcal{N}_{\mathrm{def}})\right\}=O\left(\frac{1}{d^3}+\frac{d}{k}+\frac{d^2}{k^2}\right).\label{eq:holevo_purity_difference}
\end{equation}
Hence, $k\gg d$ is sufficient for the Holevo capacity difference to vanish with probability tending to one in the joint asymptotic limit, and in this regime both Holevo capacities vanish. Since Lemma~\ref{lem:purity} and Proposition~\ref{prop:output_purity} hold for all $d\geq2$ and $k\geq2$, the constants in Eqs.~\eqref{eq:holevo_def_purity}--\eqref{eq:holevo_purity_difference} are universal, and Eq.~\eqref{eq:holevo_purity_difference} proves Theorem~\ref{thm:main}(ii). Applying Lemma~\ref{lem:purity} directly to $\mathcal{N}_{\mathrm{sw}}^{\mathrm{dep}}$ also gives $\chi(\mathcal{N}_{\mathrm{sw}}^{\mathrm{dep}})\leq\log_2(1+1/d^3)$, which improves the estimate $\frac{\log_2(2d)}{2d^2}+g\bigl(\frac{1}{2d^2}\bigr)$ used above and is consistent with the exact expression of $\chi(\mathcal{N}_{\mathrm{sw}}^{\mathrm{dep}})$ derived in Ref.~\cite{PhysRevLett.120.120502}.

For the Holevo capacity, the second route is stronger, but we keep the first one because, unlike the purity argument, it extends to the classical capacity, as we discuss next.

\subsection{Extension to classical capacity}\label{subsec:classical_capacity}
We extend the preceding analysis to the classical capacity, which characterizes the maximum asymptotic rate of reliable classical communication through a quantum channel. It is given by the regularized Holevo capacity $C(\mathcal{N})=\lim_{n\to\infty}\frac{1}{n}\chi(\mathcal{N}^{\otimes n})$~\cite{Holevo1998capacity,Schumacher1997sending,Watrous2018}. Regularization is needed because the Holevo capacity is not additive in general~\cite{hastings2009superadditivity}, so that entangled encodings across repeated uses of the same switched or definite-order channel may increase the achievable rate. Shirokov's continuity bound~\cite[Proposition~30, Eq.~(81)]{10.1063/1.4987135}, which refines earlier bounds by Leung and Smith~\cite{Leung2009continuity}, also applies to the classical capacity, yielding
\begin{equation}
\left|C(\mathcal{N}_{\mathrm{sw}})-C(\mathcal{N}_{\mathrm{def}})\right|\leq 2\varepsilon\log_2(2d)+g(\varepsilon),\label{eq:classical_capacity_continuity}
\end{equation}
where $\varepsilon=\frac12\|\Delta\|_\diamond$ and $C(\mathcal{N}_{\mathrm{def}}^{\mathrm{ext}}) =C(\mathcal{N}_{\mathrm{def}})$, since adjoining a fixed output state does not affect classical capacity. Compared with Eq.~\eqref{eq:holevo_continuity}, the logarithmic term differs only by a factor of two. Consequently, the same diamond norm bounds give upper bounds of the same order for the classical-capacity difference. As for Theorem~\ref{thm:Shirokov_continuity}, Eq.~\eqref{eq:classical_capacity_continuity} holds for any two channels with the same input and output spaces, with $\log_2(2d)$ replaced by the logarithm of the output dimension. For fixed $d$, applying it to the pairs $(\mathcal{N}_{\mathrm{sw}},\mathcal{N}_{\mathrm{sw}}^{\mathrm{dep}})$ and $(\mathcal{N}_{\mathrm{def}},\mathcal{N}_{\mathrm{dep}})$ as in Section~\ref{subsubsec:fixed_d_holevo}, and using $C(\mathcal{N}_{\mathrm{dep}})=0$, shows that, with probability at least $1-2/k$, $\left|C(\mathcal{N}_{\mathrm{sw}})-C(\mathcal{N}_{\mathrm{def}})-C(\mathcal{N}_{\mathrm{sw}}^{\mathrm{dep}})\right|=O\bigl((\log k)^{3/2}/\sqrt{k}\bigr)$, where $C(\mathcal{N}_{\mathrm{sw}}^{\mathrm{dep}})=\chi(\mathcal{N}_{\mathrm{sw}}^{\mathrm{dep}})>0$, since $\mathcal{N}_{\mathrm{sw}}^{\mathrm{dep}}$ is entanglement breaking (Section~\ref{subsec:quantum_switch}). This completes the proof of Theorem~\ref{thm:main}(i). In the joint limit $d,k\to\infty$, the condition $k\gg d^{3/2}\log d$ is sufficient for $\left|C(\mathcal{N}_{\mathrm{sw}}) -C(\mathcal{N}_{\mathrm{def}})\right|\to0$ with probability tending to one. Using instead the refined estimate in Eq.~\eqref{eq:refined_joint}, as in the first route of Section~\ref{subsubsec:improved_joint}, we obtain, with probability at least $1-e^{-d^2}$, $\left|C(\mathcal{N}_{\mathrm{sw}})-C(\mathcal{N}_{\mathrm{def}})\right|=O\bigl(d^{-2}\log d+\sqrt{d/k}\,\log d\bigr)$, with a universal constant. 

This improves the sufficient condition to $k \gg d \log^2 d$. The same bound holds for both capacities.  Applying Eq. \eqref{eq:classical_capacity_continuity} to the pairs $(\mathcal{N}_{\mathrm{sw}}, \mathcal{N}_{\mathrm{sw}}^{\mathrm{dep}})$ and $(\mathcal{N}_{\mathrm{def}}, \mathcal{N}_{\mathrm{dep}})$, with the bounds on $\| \mathcal{N}_{\mathrm{sw}} - \mathcal{N}_{\mathrm{sw}}^{\mathrm{dep}}\|_{\diamond}$ and $\| \mathcal{N}_{\mathrm{def}} -\mathcal{N}_{\mathrm{dep}}\|_{\diamond}$ stated after Eq. \eqref{eq:refined_joint},  each holding with probability at least  $1 - e^{-d^2}$, and using  $C(\mathcal{N}_{\mathrm{dep}}) = 0$ and  $C(\mathcal{N}_{\mathrm{sw}}^{\mathrm{dep}}) = \chi(\mathcal{N}_{\mathrm{sw}}^{\mathrm{dep}}) \leq \log_2(1 + 1/(d^3))$, we find that $C(\mathcal{N}_{\mathrm{sw}})$ and $C(\mathcal{N}_{\mathrm{def}})$ are both $O(d^{-2} \log (d) + \sqrt{d/k} \log (d))$. From $ |a - b|\leq \max\{a, b\}$ for $a, b \geq 0$, these two bounds also imply Equation \eqref{eq:theorem1eqforcapacities}. Then, all the bounds of Theorem~\ref{thm:main}(iii) hold  with probability at least $1 - 2 e^{-d^2}$, which proves Theorem~\ref{thm:main}(iii). In particular, for $k \gg d \log^2 (d)$, both classical capacities vanish with probability tending to one.

The purity argument of the second route does not extend directly to the classical capacity. The regularization involves the outputs of $\mathcal{N}^{\otimes n}$ for inputs entangled across channel uses, and the maximal output purity of a tensor product of channels is not, in general, the product of the individual ones~\cite{hayden2008counterexamples}. Whether the condition $k\gg d$ is also sufficient for the classical capacity difference therefore remains open.

\section{Conclusion and future directions} \label{sec:conclusion}
In this work, we investigated the communication advantage of the quantum switch constructed from two independent Haar-Stinespring random quantum channels in two asymptotic limits: fixed system dimension $d$ with environment dimension $k\to\infty$, and joint scaling of $d,k\to\infty$. We bounded the absolute Holevo capacity difference between the switched and definite-order channels using a continuity inequality involving diamond norm distances, both between the two channels and from their completely depolarizing counterparts. These distances were estimated through Haar-averaged Choi moments computed using Weingarten calculus, and concentration of measure extended the averaged bounds to individual random channel realizations with high probability. In the joint limit, the Haar-averaged bounds give $k\gg d^{3/2}$ as a sufficient condition for the diamond norm distance to vanish, and $k\gg d^{3/2}\log d$ for the capacity differences. These estimates can be sharpened by averaging at a fixed input state, exploiting the unitary covariance of the ensemble, and combining this with an $\varepsilon$-net over input states. This shows that $k\gg d$ is sufficient for the diamond norm distance to vanish, so the switched and extended definite-order channels become asymptotically indistinguishable. A bound on the purity of the channel outputs shows that the same condition $k\gg d$ ensures that the Holevo capacity difference vanishes with probability tending to one. For the regularized classical capacity, the continuity bound yields the condition $k\gg d\log^2 d$. The result follows because, in these regimes, the Holevo and classical capacities of the switched and definite-order channels themselves vanish. For fixed $d$ with $k\to\infty$, instead, the expected diamond norm distance converges to its completely depolarizing value $1/d^2$, and, with probability at least $1-2/k$, the capacity differences lie within $O\bigl((\log k)^{3/2}/\sqrt{k}\bigr)$ of the strictly positive capacities of the switch of two completely depolarizing channels. These results compare the random channels with their Haar average, the completely depolarizing channel. For $d\ll k\ll d^2$, this comparison holds for the composed and switched channels, but not for the individual channels, which remain far from the completely depolarizing channel. Our results specify a sufficient scaling of the environment dimension relative to the system dimension under which the advantage disappears.

Our analysis relies on upper bounds rather than exact evaluations of the capacity differences, so the derived scaling conditions are sufficient but need not be sharp. Moreover, the numerical constants introduced by the $\varepsilon$-net make our bounds informative only in high dimensions. Several questions remain open. First, our approach compares both channels with the completely depolarizing channel, and the rank bound in Eq.~\eqref{eq:rank_bound_def} shows that this comparison fails for $k\ll d$. The behavior of the capacity difference for $k\lesssim d$, where the capacities can remain non-zero, therefore requires different methods. Second, the purity argument does not extend to the regularized classical capacity, and it is not known whether $k\gg d$ also suffices for the classical capacity difference to vanish. Finally, we restricted the asymptotic analysis to $k_1=k_2=k$, although our Choi-moment calculations hold for distinct environment dimensions $k_1$ and $k_2$.

Further directions include extending the analysis to other random channel constructions, such as Wishart-based and random-unitary models~\cite{10.1063/5.0038838}, to understand better the roles of dimensional scaling, randomness, and channel structure. Another possibility is to estimate more precisely the diamond norm distance between Haar-Stinespring random channels and the completely depolarizing channel, which coincides with their ensemble average and underlies the qualitative expectation discussed in Section~\ref{sec:introduction}, beyond the estimates of Proposition~\ref{prop:betterbounds} and Theorem~\ref{thm:uniform_bound}. This could characterize how individual random channels approach their average across different asymptotic regimes, building on related results on the asymptotic diamond norm distance between independent random channels~\cite{Nechita2018} and on random-unitary channels that approximate the completely depolarizing channel~\cite{hayden2004randomizing}. Finally, previous work has linked communication advantages of the quantum switch to the non-commutativity of Kraus operators~\cite{PhysRevA.101.012340}, a connection later made precise for Pauli channels~\cite{PhysRevA.111.012605}. Examining this algebraic property alongside random channel statistics could provide further insight into the mechanisms underlying communication advantages and their asymptotic behavior.

\section*{Acknowledgments}
We acknowledge the financial support of the Finnish Ministry of Education and Culture through the Quantum Doctoral Education Pilot Program (QDOC VN/3137/2024-OKM-4) and the Research Council of Finland through the Finnish Quantum Flagship project (358877, Aalto University).  R.D. acknowledges financial support from the Academy of Finland, grants no. 349199, 353832, and 368477.

\section*{Author contributions and AI disclosure}
V.~V.~Prem and R.~J\"antti proposed the research question. V.~V.~Prem, R.~Di~Candia, and A.~Bisio contributed to the analytical derivations and mathematical proofs. All authors contributed to the writing. During the revision of the manuscript, an AI-assisted review with Claude Opus 5.5 (Anthropic) and GPT-6.2 (OpenAI) suggested a refinement of the original analytical approach presented in Sections \ref{subsec:diamond_concentration} and \ref{subsec:expected_diamond_bound}.  This led to the improved bounds presented in Section \ref{subsec:refined_joint}. All mathematical arguments were independently checked and validated by the authors. All results were checked by the authors, who take full responsibility for the content of this paper.

\appendix

\section{Proof of Theorem~\ref{thm:diamond_concentration}}\label{sec:concentration_of_diamond_distance_proof}
We begin with a concentration inequality for Lipschitz functions on products of compact matrix groups~\cite[Theorem~5.17]{Meckes_2019}.
\begin{lemma}[Concentration on product unitary groups]\label{lem:concentration_of_lipschitz_functions}
Let $U_1\in\mathrm{U}(dk_1)$ and $U_2\in\mathrm{U}(dk_2)$ be independent Haar-distributed unitaries, and equip their product space with the Hilbert-Schmidt metric $d_{\mathrm{prod}}\bigl((U_1,U_2),(U_1',U_2')\bigr) =\left(\|U_1-U_1'\|_2^2+\|U_2-U_2'\|_2^2\right)^{1/2}.$ For any $L$-Lipschitz function $F:\mathrm{U}(dk_1)\times\mathrm{U}(dk_2) \to\mathbb{R}$ and every $t>0$,
\begin{equation}
\mathbb{P}\left(F(U_1,U_2)-\mathbb{E}F(U_1,U_2)\geq t\right)\leq\exp\left(-\frac{(\min\{dk_1,dk_2\}-2)t^2}{24L^2}\right).\label{eq:unitary_concentration_general}
\end{equation}
\end{lemma}
In our setting, the independent Haar-random unitaries $U_1$ and $U_2$ generate the Stinespring isometries $V_1$ and $V_2$, respectively. We define $F(U_1,U_2):=\left\|\mathcal{N}_{\mathrm{sw}}^{U_1,U_2}-\mathcal{N}_{\mathrm{def}}^{\mathrm{ext},U_1,U_2}\right\|_\diamond.$ To apply Lemma~\ref{lem:concentration_of_lipschitz_functions}, it remains to establish a Lipschitz constant $L$ for $F$ with respect to the product Hilbert-Schmidt metric. By the reverse triangle inequality for the diamond norm, followed by the triangle inequality, we obtain
\begin{align}
|F(U_1,U_2)-F(U_1',U_2')|
&\leq\Big\|\bigl(\mathcal{N}_{\mathrm{sw}}^{U_1,U_2}-\mathcal{N}_{\mathrm{def}}^{\mathrm{ext},U_1,U_2}\bigr)-\bigl(\mathcal{N}_{\mathrm{sw}}^{U_1',U_2'}-\mathcal{N}_{\mathrm{def}}^{\mathrm{ext},U_1',U_2'}\bigr)\Big\|_\diamond\nonumber\\&\leq\left\|\mathcal{N}_{\mathrm{sw}}^{U_1,U_2}-\mathcal{N}_{\mathrm{sw}}^{U_1',U_2'}\right\|_\diamond+\left\|\mathcal{N}_{\mathrm{def}}^{\mathrm{ext},U_1,U_2}-\mathcal{N}_{\mathrm{def}}^{\mathrm{ext},U_1',U_2'}\right\|_\diamond.\label{eq:lipschitz_split_switch_det}
\end{align}
Thus, it suffices to bound the variations of the switched and extended definite-order channels separately. If these are Lipschitz continuous with constants $L_{\mathrm{sw}}$ and $L_{\mathrm{def}}$, respectively, then
\begin{equation}
|F(U_1,U_2)-F(U_1',U_2')| \leq (L_{\mathrm{sw}}+L_{\mathrm{def}})d_{\mathrm{prod}}\bigl((U_1,U_2),(U_1',U_2')\bigr).\label{eq:combined_lipschitz_constants}
\end{equation}
Hence, $L=L_{\mathrm{sw}}+L_{\mathrm{def}}$ is a valid Lipschitz constant for $F$. To derive these constants, we use the following bound relating the diamond norm distance between channels to the operator-norm distance between their Stinespring isometries.
\begin{lemma}[Diamond norm bound using Stinespring isometries]\label{lem:KSW}
Let $\Phi$ and $\Psi$ be quantum channels with Stinespring isometries $V_\Phi,V_\Psi:\mathbb{C}^{d_{\mathrm{in}}}\to\mathbb{C}^{d_{\mathrm{out}}}\otimes\mathbb{C}^k$ defined on a common environment. Then $\|\Phi-\Psi\|_\diamond\leq 2\|V_\Phi-V_\Psi\|_\infty.$
\end{lemma}
This bound follows from the continuity theorem for Stinespring dilations~\cite{10.1109/TIT.2008.917696,10.1063/1.5134660}. It can also be verified directly. For any $X$ with $\|X\|_1=1$, writing $\tilde V_\Phi:=V_\Phi\otimes I$ and $\tilde V_\Psi:=V_\Psi\otimes I$, we have $\tilde V_\Phi X\tilde V_\Phi^\dagger-\tilde V_\Psi X\tilde V_\Psi^\dagger=(\tilde V_\Phi-\tilde V_\Psi)X\tilde V_\Phi^\dagger+\tilde V_\Psi X(\tilde V_\Phi-\tilde V_\Psi)^\dagger$. Since the partial trace over the environment is contractive in trace norm and $\|V_\Phi\|_\infty=\|V_\Psi\|_\infty=1$, Hölder's inequality gives $\|((\Phi-\Psi)\otimes\mathrm{id})(X)\|_1\leq2\|V_\Phi-V_\Psi\|_\infty$. We apply Lemma~\ref{lem:KSW} separately to the switched and extended definite-order channels.

We first consider the switched-channel contribution in Eq.~\eqref{eq:lipschitz_split_switch_det}. To apply Lemma~\ref{lem:KSW}, we construct a Stinespring isometry for the quantum switch on a common environment. The individual channel isometries admit the Kraus representations $ V_1=\sum_i K_i^{(1)}\otimes|e_i\rangle_{E_1}$ and $V_2=\sum_j K_j^{(2)}\otimes|e_j\rangle_{E_2}$ where $\{|e_i\rangle_{E_1}\}_i$ and $\{|e_j\rangle_{E_2}\}_j$ are orthonormal bases of the respective environment spaces. We express both channel orderings on the common output–environment space $\mathbb{C}^d\otimes\mathbb{C}^{k_1} \otimes\mathbb{C}^{k_2}$, defining
\begin{align}
V_{21}&:=P_{21}(V_2\otimes I_{E_1})V_1 =\sum_{i,j}K_j^{(2)}K_i^{(1)} \otimes|e_i\rangle_{E_1}|e_j\rangle_{E_2}, \nonumber\\
V_{12} &:=(V_1\otimes I_{E_2})V_2 =\sum_{i,j}K_i^{(1)}K_j^{(2)} \otimes|e_i\rangle_{E_1}|e_j\rangle_{E_2},\label{eq:V21_V12_definition}
\end{align}
where $P_{21}$ permutes the environment factors from $E_2\otimes E_1$ to $E_1\otimes E_2$, leaving the target system unchanged. No permutation is required for $V_{12}$. For the fixed control input $|+\rangle \langle+|$, the Stinespring isometry of the switched channel is
\begin{equation}
V_{\mathrm{sw}}=\frac{1}{\sqrt{2}}\left(V_{21}\otimes|0\rangle_c+V_{12}\otimes|1\rangle_c\right).\label{eq:Vsw_definition}
\end{equation}
Since $V_{21}$ and $V_{12}$ are isometries and the control states are orthogonal, $V_{\mathrm{sw}}^\dagger V_{\mathrm{sw}}=I_d$. Moreover, tracing out the environments recovers the switched channel, $\operatorname{Tr}_{E_1E_2}\left[V_{\mathrm{sw}}\rho V_{\mathrm{sw}}^\dagger\right]=\mathcal{N}_{\mathrm{sw}}(\rho),$ as defined in Eq.~\eqref{eq:switch_block_action}. We compare two realizations $(U_1,U_2)$ and $(U_1',U_2')$, with corresponding isometries $(V_1,V_2)$ and $(V_1',V_2')$. Define $\delta_i:=\|V_i-V_i'\|_\infty$ for $i\in\{1,2\}$. For the first branch, we have
\begin{equation}
V_{21}-V_{21}'=P_{21}\Big[((V_2-V_2')\otimes I_{E_1})V_1+(V_2'\otimes I_{E_1})(V_1-V_1')\Big].
\end{equation}
Since $P_{21}$ is unitary and $\|V_i\|_\infty=\|V_i'\|_\infty=1$, the triangle inequality and submultiplicativity of the operator norm give $\|V_{21}-V_{21}'\|_\infty\leq\delta_1+\delta_2.$ The same argument for $V_{12}$ yields $\|V_{12}-V_{12}'\|_\infty\leq\delta_1+\delta_2$. Combining both branches, we obtain
\begin{equation}
V_{\mathrm{sw}}-V_{\mathrm{sw}}'=\frac{1}{\sqrt{2}} \left[(V_{21}-V_{21}')\otimes|0\rangle_c+(V_{12}-V_{12}')\otimes|1\rangle_c\right].\label{eq:Vsw_difference}
\end{equation}
By the orthogonality of the control states,
\begin{equation}
\|V_{\mathrm{sw}}-V_{\mathrm{sw}}'\|_\infty^2\leq\frac12\left(\|V_{21}-V_{21}'\|_\infty^2+\|V_{12}-V_{12}'\|_\infty^2\right)\leq(\delta_1+\delta_2)^2.\label{eq:Vsw_norm_bound}
\end{equation}
Taking the square root and applying Lemma~\ref{lem:KSW} gives
\begin{equation}
\left\|\mathcal{N}_{\mathrm{sw}}^{U_1,U_2}-\mathcal{N}_{\mathrm{sw}}^{U_1',U_2'}\right\|_\diamond\leq2\|V_{\mathrm{sw}}-V_{\mathrm{sw}}'\|_\infty\leq 2(\delta_1+\delta_2).\label{eq:switch_diamond_delta_bound}
\end{equation}
The Stinespring isometries satisfy $V_i=U_i\,(I_d\otimes|e\rangle_{E_i})$, and similarly for $V_i'$, where $|e\rangle_{E_i}\in\mathbb{C}^{k_i}$ is the fixed environment state introduced in Section~\ref{subsec:haar_random_channels}. Consequently,
\begin{equation}
\delta_i =\|V_i-V_i'\|_\infty\leq\|U_i-U_i'\|_\infty\leq\|U_i-U_i'\|_2,\qquad i\in\{1,2\}.\label{eq:delta_unitary_bound}
\end{equation}
Substituting into Eq.~\eqref{eq:switch_diamond_delta_bound} and applying the Cauchy–Schwarz inequality, we obtain
\begin{equation}
\left\|\mathcal{N}_{\mathrm{sw}}^{U_1,U_2}-\mathcal{N}_{\mathrm{sw}}^{U_1',U_2'}\right\|_\diamond\leq2\left(\|U_1-U_1'\|_2+\|U_2-U_2'\|_2\right)\leq2\sqrt{2}\,d_{\mathrm{prod}}\bigl((U_1,U_2),(U_1',U_2')\bigr).\label{eq:switch_final_lipschitz_bound}
\end{equation}
Thus, $L_{\mathrm{sw}}=2\sqrt{2}$ is a valid Lipschitz constant for the switched-channel contribution.

We next consider the extended definite-order channel $\mathcal{N}_{\mathrm{def}}^{\mathrm{ext}}$. Adjoining a fixed, input-independent control state preserves the diamond norm distance between channel realizations. Since the definite-order channel $\mathcal{N}_{\mathrm{def}} =\mathcal{N}_1\circ\mathcal{N}_2$ has Stinespring isometry $V_{12}$, Lemma~\ref{lem:KSW} gives
\begin{equation}
\left\|\mathcal{N}_{\mathrm{def}}^{U_1,U_2}-\mathcal{N}_{\mathrm{def}}^{U_1',U_2'}\right\|_\diamond\leq 2\|V_{12}-V_{12}'\|_\infty\leq 2(\delta_1+\delta_2)\leq 2\sqrt{2}\,d_{\mathrm{prod}}\bigl((U_1,U_2),(U_1',U_2')\bigr).\label{eq:det_final_lipschitz_bound}
\end{equation}
Hence, $L_{\mathrm{def}}=2\sqrt{2}$ is a valid Lipschitz constant for the extended definite-order channel. Combining Eqs.~\eqref{eq:switch_final_lipschitz_bound} and~\eqref{eq:det_final_lipschitz_bound} with Eq.~\eqref{eq:lipschitz_split_switch_det}, we obtain
\begin{equation}
|F(U_1,U_2)-F(U_1',U_2')|\leq4\sqrt{2}\,d_{\mathrm{prod}}\bigl((U_1,U_2),(U_1',U_2')\bigr).\label{eq:final_lipschitz_switch_det}
\end{equation}
Thus, $L=4\sqrt{2}$ is a valid Lipschitz constant for $F$. Substituting this into Eq.~\eqref{eq:unitary_concentration_general} gives $24L^2=768$. Applying Lemma~\ref{lem:concentration_of_lipschitz_functions} to both $F$ and $-F$ and using the union bound yields the two-sided bound in Theorem~\ref{thm:diamond_concentration}, completing the proof.

\section{Evaluation of Haar-averaged Choi moments}\label{sec:computing_haar_random_averages}
We evaluate the Haar expectations in Eq.~\eqref{eq:expected_HS_distance_general} by expressing the corresponding Choi traces in terms of Stinespring matrix elements. The independence of the two Haar-random channels allows the expectations to factorize into moments of the individual Haar-distributed unitaries. We evaluate these moments using the following second-moment Haar formula.
\begin{lemma}[Second-moment Haar formula]\label{lem:weingarten_formula}
Let $U\in\mathrm{U}(D)$ be Haar-distributed, with $D\geq2$. Then
\begin{equation}
\label{eq:weingarten_explicit}
\begin{aligned}
\mathbb{E}\bigl[U_{x_1,\alpha_1}U_{x_2,\alpha_2}\overline{U_{y_1,\beta_1}}\overline{U_{y_2,\beta_2}}\bigr]&=\frac{\delta_{x_1y_1}\delta_{x_2y_2}\delta_{\alpha_1\beta_1}\delta_{\alpha_2\beta_2}+\delta_{x_1y_2}\delta_{x_2y_1}\delta_{\alpha_1\beta_2}\delta_{\alpha_2\beta_1}}{D^2-1}\\
&\quad-\frac{\delta_{x_1y_1}\delta_{x_2y_2}\delta_{\alpha_1\beta_2}\delta_{\alpha_2\beta_1}+\delta_{x_1y_2}\delta_{x_2y_1}\delta_{\alpha_1\beta_1}\delta_{\alpha_2\beta_2}}{D(D^2-1)}.
\end{aligned}
\end{equation}
\end{lemma}
Eq.~\eqref{eq:weingarten_explicit} is the second-moment case of the unitary Weingarten formula~\cite[Corollary~2.4]{Collins2006}. It follows by evaluating the contributions from the permutations in $S_2=\{e,(12)\}$, whose Weingarten coefficients are $\frac{1}{D^2-1}$ and $\frac{-1}{D(D^2 -1)}$, respectively. In our setting, we obtain the Stinespring isometries $V_i$ by restricting $U_i\in\mathrm{U}(dk_i)$ to fixed input subspaces. Their matrix elements therefore satisfy Eq.~\eqref{eq:weingarten_explicit} with $D=dk_i$, for $i\in\{1,2\}$. We apply this formula separately to the two independent isometries and sum the resulting Kronecker-delta contractions. Although tensor-network diagrams~\cite{Mele2024introductiontohaar} can also evaluate Haar averages, we use the index-based formulation to track these contractions explicitly.

\subsection{Second moments of the definite-order Choi operators} \label{subsec:haar_average_J00}
We first evaluate $\mathbb{E}\operatorname{Tr}(J_{00}^2)$ for $\Lambda_{00}=\mathcal{N}_2\circ\mathcal{N}_1$. Throughout the following Haar-moment calculations, we use $i,j$ and $\beta,\gamma$ for the input and output system indices, respectively, and $a,b,p,q$ for the intermediate system indices, all ranging over $[d]:=\{1,2,\ldots,d\}$. The environment indices $e,f\in[k_1]$ and $m,n\in[k_2]$ correspond to $E_1$ and $E_2$, respectively. The matrix elements of the Stinespring isometries are $(V_1)_{ae,i}=\langle a,e|V_1|i\rangle$ and $(V_2)_{\beta m,a}=\langle\beta,m|V_2|a\rangle.$ The composite isometry $V_{21}$, defined in Eq.~\eqref{eq:V21_V12_definition}, has matrix elements $(V_{21})_{\beta em,i}=\sum_{a=1}^{d}(V_2)_{\beta m,a}(V_1)_{ae,i},$ where the environment factors are ordered as $E_1\otimes E_2$. Using the unnormalized Choi representation and tracing over both environments, we obtain
\begin{equation}
(J_{00})_{\beta i;\gamma j}=\sum_{a,b,e,m}(V_2)_{\beta m,a}(V_1)_{ae,i}\,\overline{(V_2)_{\gamma m,b}}\,\overline{(V_1)_{be,j}}.\label{eq:matrix_elements_of_composition}
\end{equation}
Using $\operatorname{Tr}(J_{00}^2)=\sum_{i,j,\beta,\gamma}(J_{00})_{\beta i;\gamma j}(J_{00})_{\gamma j;\beta i}$ and the independence of $V_1$ and $V_2$, the Haar expectation factorizes as
\begin{equation}
\begin{aligned}
\mathbb{E}\operatorname{Tr}(J_{00}^2)=&\sum\mathbb{E}_{V_1}\Big[(V_1)_{ae,i}(V_1)_{pf,j}\overline{(V_1)_{be,j}}\,\overline{(V_1)_{qf,i}}\Big]\\&\qquad\times\mathbb{E}_{V_2}\Big[(V_2)_{\beta m,a}(V_2)_{\gamma n,p}\overline{(V_2)_{\gamma m,b}}\,\overline{(V_2)_{\beta n,q}}\Big],\label{eq:weingarten_composition_1}
\end{aligned}
\end{equation}
where the summation runs over all indices $i,j,\beta,\gamma, a,b,p,q,e,f,m,n$. We apply Lemma~\ref{lem:weingarten_formula} separately to the two second-order Haar moments, with $D_i=dk_i$. Defining $P_i= \frac{1}{D_i^2-1}$ and $Q_i=\frac{1}{D_i(D_i^2-1)}$, the corresponding expectations are
\begin{equation}
\begin{aligned}
&\mathbb{E}_{V_1}\Big[(V_1)_{ae,i}(V_1)_{pf,j}\overline{(V_1)_{be,j}}\,\overline{(V_1)_{qf,i}}\Big]=P_1(T_{11}+T_{12})-Q_1(T_{13}+T_{14}),\\[1mm]
&\mathbb{E}_{V_2}\Big[(V_2)_{\beta m,a}(V_2)_{\gamma n,p}\overline{(V_2)_{\gamma m,b}}\,\overline{(V_2)_{\beta n,q}}\Big]=P_2(S_{11}+S_{12})-Q_2(S_{13}+S_{14}),
\end{aligned} \label{eq:weingarten_moments_J00}
\end{equation}
where the Kronecker-delta contractions are $T_{11}=\delta_{ab}\delta_{pq}\delta_{ij}$, $T_{12}=\delta_{ef}\delta_{aq}\delta_{pb}$, $T_{13}=\delta_{ab}\delta_{pq}$, $T_{14}=\delta_{ef}\delta_{aq}\delta_{pb}\delta_{ij}$ and $S_{11}=\delta_{\beta\gamma}\delta_{ab}\delta_{pq}$, $S_{12}=\delta_{mn}\delta_{aq}\delta_{pb}$, $S_{13}=\delta_{\beta\gamma}\delta_{aq}\delta_{pb}$, $S_{14}=\delta_{mn}\delta_{ab}\delta_{pq}$. Substituting these expansions into Eq.~\eqref{eq:weingarten_composition_1} and summing over the Kronecker-delta contractions yields
\begin{equation}
\begin{aligned}
\mathbb{E}\operatorname{Tr}(J_{00}^2)=\frac{d^2}{(d^2k_1^2-1)(d^2k_2^2-1)}&\Bigl[d^4k_1k_2+d^2k_1^2k_2^2+d^2k_1^2k_2-d^2k_1^2-2d^2k_1k_2\\&\qquad-d^2k_2-k_1^2k_2+k_1k_2-k_2^2+k_2+1\Bigr].
\end{aligned}\label{eq:haar_average_J00_final}
\end{equation}

For the reversed composition $\Lambda_{11}=\mathcal{N}_1\circ\mathcal{N}_2$, the roles of the independent Haar-random isometries $V_1$ and $V_2$ are interchanged. Since both have the same system dimension, the corresponding Haar average follows by interchanging $k_1$ and $k_2$ in Eq.~\eqref{eq:haar_average_J00_final}, giving
\begin{equation}
\begin{aligned}
\mathbb{E}\operatorname{Tr}(J_{11}^2)=\frac{d^2}{(d^2k_1^2-1)(d^2k_2^2-1)}&\Bigl[d^4k_1k_2+d^2k_1^2k_2^2+d^2k_1k_2^2-d^2k_2^2-2d^2k_1k_2\\&\qquad-d^2k_1-k_1k_2^2+k_1k_2-k_1^2+k_1+1\Bigr].
\end{aligned}\label{eq:haar_average_J11_final}
\end{equation}

\subsection{Mixed and off-diagonal Choi moments}\label{subsec:haar_average_mixed_offdiagonal}
We next evaluate $\mathbb{E}\operatorname{Tr}(J_{00}J_{11})$, retaining the index conventions introduced in the preceding subsection. The matrix elements of $J_{00}$ are given in Eq.~\eqref{eq:matrix_elements_of_composition}. For $\Lambda_{11}=\mathcal{N}_1\circ\mathcal{N}_2$, reversing the order of the Stinespring isometries gives
\begin{equation}
(J_{11})_{\gamma j;\beta i}=\sum_{p,q,f,n}(V_1)_{\gamma f,p}(V_2)_{pn,j}\,\overline{(V_1)_{\beta f,q}}\,\overline{(V_2)_{qn,i}}. \label{eq:J11_matrix_elements_mixed}
\end{equation}
Using Eq.~\eqref{eq:matrix_elements_of_composition} and the trace identity $\operatorname{Tr}(J_{00}J_{11})=\sum_{i,j,\beta,\gamma}(J_{00})_{\beta i;\gamma j}(J_{11})_{\gamma j;\beta i}$, the independence of $V_1$ and $V_2$ yields
\begin{equation}
\begin{aligned}
\mathbb{E}\operatorname{Tr}(J_{00}J_{11})=&\sum\mathbb{E}_{V_1}\Big[(V_1)_{ae,i}(V_1)_{\gamma f,p}\overline{(V_1)_{be,j}}\,\overline{(V_1)_{\beta f,q}}\Big]\\&\qquad\times\mathbb{E}_{V_2}\Big[(V_2)_{\beta m,a}(V_2)_{pn,j}\overline{(V_2)_{\gamma m,b}}\,\overline{(V_2)_{qn,i}}\Big], \label{eq:mixed_expectation_factorized}
\end{aligned}
\end{equation}
where the summation runs over all indices $i,j,\beta,\gamma,a,b,p,q,e,f,m,n$. Applying Lemma~\ref{lem:weingarten_formula} to each second-order Haar moment and evaluating the resulting Kronecker-delta contractions yields
\begin{equation}
\mathbb{E}\operatorname{Tr}(J_{00}J_{11})=\frac{d^4k_1^2k_2^2-d^2k_1^2+d^2k_1k_2-d^2k_2^2-k_1k_2+1}{(d^2k_1^2-1)(d^2k_2^2-1)}.\label{eq:expected_J00_J11}
\end{equation}
We finally evaluate the off-diagonal moment $\mathbb{E}\operatorname{Tr} (J_{01}^{\dagger}J_{01})$. Using the definition of $\Lambda_{01}$ in Eq.~\eqref{eq:Lambda_ab_expansion} and the Kraus matrix elements $(K_e^{(1)})_{ai}=(V_1)_{ae,i}$ and $(K_m^{(2)})_{\beta a}=(V_2)_{\beta m,a}$, the unnormalized Choi representation gives
\begin{equation}
(J_{01})_{\beta i;\gamma j}=\sum_{a,b,e,m}(V_2)_{\beta m,a}(V_1)_{ae,i}\,\overline{(V_1)_{\gamma e,b}}\,\overline{(V_2)_{bm,j}}.  \label{eq:J01_matrix_elements}
\end{equation}
Unlike the diagonal Choi operators, $J_{01}$ is not generally Hermitian. We therefore consider its squared Hilbert-Schmidt norm, $\operatorname{Tr}(J_{01}^{\dagger}J_{01})=\sum_{i,j,\beta,\gamma}|(J_{01})_{\beta i;\gamma j}|^2.$ Substituting Eq.~\eqref{eq:J01_matrix_elements} and factorizing the Haar expectation gives
\begin{equation}
\begin{aligned}
\mathbb{E}\operatorname{Tr}(J_{01}^{\dagger}J_{01})&=\sum\mathbb{E}_{V_1}\Big[(V_1)_{pf,i}(V_1)_{\gamma e,b}\overline{(V_1)_{ae,i}}\,\overline{(V_1)_{\gamma f,q}}\Big]\\&\qquad\times\mathbb{E}_{V_2}\Big[(V_2)_{\beta n,p}(V_2)_{bm,j}\overline{(V_2)_{\beta m,a}}\,\overline{(V_2)_{qn,j}}\Big].\label{eq:J01_factorized_expectation}
\end{aligned}
\end{equation}
The cross-order Kraus products in $\Lambda_{01}$ produce different index pairings from those of the definite-order channels. Applying the same Weingarten contraction procedure gives
\begin{equation}
\mathbb{E}\operatorname{Tr}(J_{01}^{\dagger}J_{01})=\frac{d^2(d^2k_1+k_1^2-k_1-1)(d^2k_2+k_2^2-k_2-1)}{(d^2k_1^2-1)(d^2k_2^2-1)}. \label{eq:expected_J01_HS_moment}
\end{equation}
Substituting the Haar moments from Eqs.~\eqref{eq:haar_average_J00_final}, \eqref{eq:haar_average_J11_final}, \eqref{eq:expected_J00_J11}, and~\eqref{eq:expected_J01_HS_moment} into Eq.~\eqref{eq:expected_HS_distance_general} and simplifying yields the expected squared Hilbert-Schmidt distance $\mathbb{E}\|J(\Delta)\|_2^2$ given in Eq.~\eqref{eq:expected_HS_distance_final_modified}.

\bibliographystyle{quantum}
\bibliography{bibliography}

\end{document}